\documentclass[pdflatex,iicol,sn-basic]{sn-jnl}

\usepackage{graphicx}%
\usepackage{multirow}%
\usepackage{amsmath,amssymb,amsfonts}%
\usepackage{xcolor}%
\usepackage{textcomp}%
\usepackage{booktabs}%
\usepackage{array}%
\usepackage{algorithm}%
\usepackage{algorithmicx}%
\usepackage{algpseudocode}%
\usepackage{subcaption}%
\usepackage{tikz}%
\usetikzlibrary{arrows.meta, positioning, calc, fit, shapes.geometric, backgrounds}%
\usepackage{xurl}%
\usepackage[colorinlistoftodos,textsize=scriptsize]{todonotes}

\newcommand{\fidelityref}{Section~S3}%
\newcommand{\runningtitle}{Random forest-guided trust-region Bayesian optimisation}
\newcommand{\runningauthors}{T. van der Wee, R.-I. Ciobotia and S. G. P. Castro}
\makeatletter
\def\preprint@foot{\footnotesize\rlap{\runningauthors}\hfil\textit{Preprint}\hfil\llap{\thepage}}
\def\ps@headings{%
  \def\@oddhead{\footnotesize\itshape\hfil\runningtitle\hfil}\let\@evenhead\@oddhead
  \let\@oddfoot\preprint@foot\let\@evenfoot\@oddfoot
  \let\@mkboth\@gobbletwo}
\def\ps@titlepage{%
  \let\@oddhead\@empty\let\@evenhead\@empty
  \let\@oddfoot\preprint@foot\let\@evenfoot\@oddfoot}
\makeatother
\begin{document}

\title[Random forest-guided trust-region Bayesian optimisation]{Random forest-guided trust-region Bayesian optimisation for constrained structural design in mixed-variable, conditional design spaces}

\author[1]{\fnm{Tom} \sur{van der Wee}}

\author[1]{\fnm{Raluca-Ioana} \sur{Ciobotia}}

\author*[1]{\fnm{Saullo G. P.} \sur{Castro}}\email{S.G.P.Castro@tudelft.nl}

\affil*[1]{\orgdiv{Department of Aerospace Structures \& Materials}, \orgname{Delft University of Technology}, \orgaddress{\street{Kluyverweg 1}, \postcode{2629HS} \city{Delft}, \country{The Netherlands}}}

\abstract{Crashworthiness design combines expensive, non-smooth simulations with constraints and mixed or conditional variables.
Gaussian processes (GPs) need dedicated kernels for conditional variables, whereas tree-based models handle them natively but lack a reliable uncertainty estimate.
This work extends Bayesian Optimisation inside a Grove (BOinG), a global random forest with a local GP, to constrained, conditional problems and separates its router, which selects the conditional branch, from its region builder, which places the local trust region.
Of three variants, BOinG-cEI routes by a constrained expected improvement, BOinG-inc by Thompson sampling, and FuRBO-Tree also builds the region from inspector points ranked by gradient-boosted trees.
On the constrained 15D Ackley function, FuRBO-Tree spends 75.9\% of its evaluations in the feasible region, against 24.0\% for BOinG-cEI and 12.5\% for a GP.
On a 46-topology conditional truss, BOinG-cEI finds a feasible design in all 30 seeds, against 23 for a hierarchical GP.
Neither router dominates: greedy routing is best on well-separated branches, and Thompson sampling finds the optimal branch more often on overlapping ones.
In 80 crash-tube mass-minimisation problems, the GP has the best mean rank at every level, but the lightest designs lie on the crushing-distance limit: only 13\% to 35\% of the final GP designs remain feasible on a finer mesh, against 23\% to 47\% for the tree-based variants.
BOinG-cEI is recommended for constrained, conditional problems, FuRBO-Tree when feasibility is hard to find in a continuous space, and the GP for the crash tube, after a check on a finer mesh.}


\maketitle

\section{Introduction}\label{sec:intro}

Crashworthiness design is a clear example of an expensive black-box optimisation problem, as a single crash simulation can take from several hours to a day \citep{bisagni_optimization_2002, duddeck_multidisciplinary_2008}.
These non-linear, explicit finite element simulations model large deformations, material failure and contact between structural parts, and the response is often discontinuous rather than smooth \citep{boursier_niutta_surrogate_2018}.
Small changes in geometry or material can switch a member from progressive, axial crushing to global bending or hinge forming \citep{alghamdi_collapsible_2001, boursier_niutta_surrogate_2018}, so gradient-based methods, which assume a locally smooth response, become unreliable \citep{duddeck_multidisciplinary_2008, fang_design_2017}.

In early design, the design space is in addition mixed and conditional.
In hydrogen aircraft, for example, the large liquid hydrogen tanks are placed in the fuselage \citep{adler_hydrogen-powered_2023, gallois_liquid_2024, waimer_crashworthiness_2025}, and as the airframe has to provide crushing distance before the deformations reach the tank, \citet{medina_marrero_effect_2026} concluded that crashworthiness belongs in preliminary design.
Discrete choices, such as an integral or a non-integral tank \citep{adler_hydrogen-powered_2023, waimer_crashworthiness_2025}, determine which other design variables are present.
This gives a conditional, or hierarchical, design space, a special case of the mixed-discrete space \citep{bussemaker_surrogate-based_2024}; optimising each concept separately would multiply the evaluation budget by the number of concepts.

Bayesian optimisation (BO) with Gaussian process (GP) surrogates is the common approach for expensive functions, as a GP also estimates the error of its predictions \citep{forrester_recent_2009}.
Constraints are commonly modelled by one GP each, and the acquisition function is weighted by the probability of feasibility \citep{schonlau_global_1998}.
Trust-region methods restrict the search to adaptively resized regions: TuRBO \citep{eriksson_scalable_2020}, its constrained extension SCBO \citep{eriksson_scalable_2021}, and FuRBO \citep{ascia_feasibility-driven_2025}, which targets highly constrained problems with a trust region around the best inspector points, ranked feasible first.
For a non-smooth response, \citet{boursier_niutta_surrogate_2018} fit a local surrogate in each subspace in which the response is continuous, and \citet{moustapha_learning_2022} form such regimes with a Dirichlet process mixture model.
Categorical variables are one-hot encoded, compared by a weighted Hamming distance \citep{garrido-merchan_dealing_2020}, or relaxed to continuous variables, as in SEGO-KPLS \citep{saves_constrained_nodate, bouhlel_improving_2016}, and conditional spaces need kernels for variable-size design spaces \citep{pelamatti_bayesian_2020} or the hierarchical GP models of SMT 2.0 \citep{saves_smt_2024}.

Tree-based models offer an alternative.
The Tree-structured Parzen Estimator (TPE) \citep{bergstra_algorithms_2011} models the densities of good and bad observations along the tree structure of the design space.
A random forest splits directly on a categorical or conditional variable, so no encoding is needed, and it captures a discontinuity by a split \citep{thebelt_entmoot_2021, shahriari_taking_2016}; Sequential Model-based Algorithm Configuration (SMAC) \citep{coello_sequential_2011} combines it with a Bayesian optimisation acquisition function.
Tree models, however, lack a reliable uncertainty measure, which ENTMOOT \citep{thebelt_entmoot_2021} replaces for gradient-boosted trees (GBTs) \citep{friedman_greedy_2001} by the distance to the closest observation.
\citet{deng_searching_2021} used the partition of a random forest as the region of a local GP in Bayesian Optimisation inside a Grove (BOinG), a two-stage method for unconstrained problems, tested on synthetic and hyperparameter optimisation benchmarks.

\begin{figure*}[t]
    \centering
    \includegraphics[width=\textwidth]{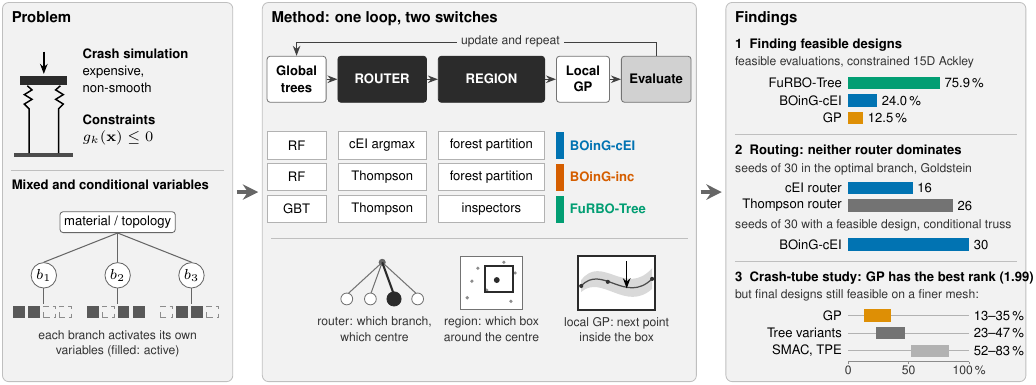}
    \caption{Overview of this work. The problem class combines an expensive, non-smooth simulation with constraints and mixed, conditional variables (left). The proposed variants share one loop, in which global tree models route the search to a branch and build a region for a local GP, and differ in two switches, the router and the region builder (centre). The main findings (right): share of feasible evaluations on the constrained 15D Ackley function, seeds whose best point lies in the optimal branch of the Goldstein function and seeds with a feasible design on the conditional truss, and share of the final designs of the crash-tube study that remain feasible on a finer mesh}
    \label{fig:overview}
\end{figure*}

Which of these tree-based approaches suits mixed-discrete, discontinuous and constrained design problems is not yet established.
This work examines whether tree-based surrogate models can efficiently identify and exploit feasible regions within a mixed-discrete, conditional design space at a limited evaluation budget.
The central idea, summarised in \autoref{fig:overview}, is that the global stage of a tree-guided hybrid performs two separable tasks: the routing, which decides the branch of the conditional space, and the region construction, which decides where the local subregion lies and how large it is.
The contributions are the following.
\begin{enumerate}
    \item BOinG-cEI, a constrained and conditional extension of BOinG, with a constrained expected improvement (cEI) based on one random forest per constraint, and with the parents of a condition fixed by the global stage.
    \item A decomposition of the hybrid into a router and a region builder, with two further variants that share the local stage: BOinG-inc routes by Thompson sampling, and FuRBO-Tree also builds the subregion from inspectors ranked feasible first by gradient-boosted trees.
    \item A comparison with paired statistical tests that attributes the differences to the router or to the region builder, on constrained and conditional benchmarks against a GP, SMAC, TPE, a hierarchical GP, FuRBO and SCBO, and on a crash-tube study of 80 mass-minimisation problems, from which a selection guide follows.
\end{enumerate}
On the conditional truss with 46 topologies, the problem class that this work targets, BOinG-cEI finds a feasible design in all 30 seeds and the lowest median mass, whereas the hierarchical GP finds no feasible design below the limit of 10000 in 7 seeds, and SMAC and TPE in 3 and 15 seeds.
On the crash tube, a mixed space without conditional variables, the GP leads instead, so the selection guide also states where the tree-based variants do not pay off.

\autoref{sec:background} gives the background, \autoref{sec:method} the variants, \autoref{sec:problems} the numerical experiments, \autoref{sec:results} the results and the selection guide, and \autoref{sec:conclusions} the conclusions; the appendices hold the settings, the benchmark definitions and the per-problem results.

\section{Background}\label{sec:background}

\subsection{Constrained Bayesian optimisation}\label{sec:bo}

The optimisation problem of a black-box function is formulated as:
\begin{equation}
    \begin{split}
    &\text{Find } \mathbf{x}^+ \in \Omega_f \\
    &\text{such that } f(\mathbf{x}^+) \leq f(\mathbf{x}), \forall \mathbf{x} \in \Omega_f
    \end{split}
    \label{eq:constrained_problem}
\end{equation}
where $\Omega_f = \{\mathbf{x} \in \Omega \mid g_i(\mathbf{x}) \leq 0, \; i = 1, \dots, N_c\}$ is the feasible region, $f : \Omega \rightarrow \mathbb{R}$ the objective function and $g_i : \Omega \rightarrow \mathbb{R}$ the $i$-th of $N_c$ constraint functions.
The search space $\Omega = [0, 1]^d$ is the unit hypercube of the $d$ normalised design variables, $\mathcal{D}$ is the set of $N$ previous observations, and the best feasible observation so far, the incumbent, is $\mathbf{x}^+$ with $f^+ = f(\mathbf{x}^+)$.

BO is an efficient tool for expensive black-box functions \citep{jones_efficient_1998}, in which an acquisition function turns the prediction of a surrogate into a single value that is optimised over the design space.
The expected improvement \citep{mockus_application_1994, jones_efficient_1998} follows from the improvement $I(\mathbf{x}) = \max\{0, f^+ - f(\mathbf{x})\}$ and the predicted mean $\mu(\mathbf{x})$ and standard deviation $\sigma(\mathbf{x})$ of the surrogate, and \citet{schonlau_global_1998} proposed scaling it by the probability of feasibility:
\begin{equation}
    \mathrm{EI}_{\mathrm{c}}(\mathbf{x}) = \mathbb{E}[I(\mathbf{x})] \prod_{i=1}^{N_c} \mathrm{P}\big(g_i(\mathbf{x}) \leq 0\big)
    \label{eq:cEI}
\end{equation}
The constraint functions are most often modelled by GPs, from whose posterior the feasibility probability follows directly \citep{schonlau_global_1998}, and if no feasible incumbent is known, the acquisition function reduces to the probability of feasibility alone \citep{gelbart_bayesian_2014}.
For the GP formulation and its kernels, see \citet{rasmussen_gaussian_2008} and \citet[Sect.~2.4]{forrester_engineering_2008}.

\subsection{Random forest surrogate models}\label{sec:rf}

Random forests \citep{breiman_random_2001} are ensembles of regression trees, in which each split is chosen to reduce the variance of the objective within the resulting groups the most and each leaf predicts a constant value.
Each tree is trained on a bootstrap sample of the observations, and each split only considers a subset of the variables.
Averaging the predictions of all trees gives a mean and variance \citep{coello_sequential_2011}:
\begin{align}
    \mu(\mathbf{x}) &= \frac{1}{T}\sum_{t=1}^T \hat{f}_t(\mathbf{x}) \label{eq:rf_mean}\\
    \sigma^2(\mathbf{x}) &= \frac{1}{T} \sum_{t=1}^T \big(\hat{f}_t(\mathbf{x}) - \mu(\mathbf{x})\big)^2 \label{eq:rf_var}
\end{align}
with $\hat{f}_t$ the prediction of tree $t$ and $T$ the number of trees.
\citet{hutter_algorithm_2014} add the mean variance within the leaves to \autoref{eq:rf_var}, a term that the forest of SMAC3 used here leaves out.

A forest is cheap to fit, is not disturbed by jumps in the response, and accepts continuous, integer and categorical variables without encoding.
Its main limitation is the uncertainty estimate, which is the disagreement between the trees and not a variance that follows from a probabilistic model \citep{shahriari_taking_2016}.
Far from the observations, all trees can route a point to the same wide leaf, giving a variance close to zero although nothing is known there, whereas the posterior variance of a GP grows between the observations (\autoref{fig:gp_rf}, Appendix~\ref{sec:settings}).
Tree-based methods therefore need an explicit exploration mechanism: the original SMAC alternates model-based and uniformly random configurations \citep{coello_sequential_2011}, and SMAC3 interleaves a random candidate with probability $0.2$ \citep{smac3_hpo_facade_nodate}.

\subsection{Bayesian optimisation inside a grove}\label{sec:boing}

BOinG \citep{deng_searching_2021} is a two-stage BO method with a global random forest and a local GP.
A BO iteration on the global forest gives a candidate $\mathbf{x}_g$, and the splits on the path of each tree to the leaf of $\mathbf{x}_g$ cut a local region around it, which has to contain at least $n_{\min}$ samples, set empirically to five times the number of dimensions.
Unlike the trust region of TuRBO, whose side length is adapted by success and failure counters \citep{eriksson_scalable_2020}, this region follows directly from the structure of the forest.
The local GP fitted in the region is augmented with a sparse GP of the observations outside it, the Local GP with Global Augmentation (LGPGA), and while fewer than $n_{\min}$ observations are available, a full GP on all observations is used.

BOinG is formulated for unconstrained problems, and its subspace code is no longer distributed with SMAC3.
The size of its subregion is set indirectly by the heuristic $n_{\min} = 5d$, which is unrelated to the complexity of the problem, and its location follows from a forest fitted on few early observations, so a confidently wrong forest makes the local stage spend its budget in a region without the global optimum.

\section{Method}\label{sec:method}

BOinG is selected as the starting point, as its forest already divides the search space into regions with clear boundaries, in which a dedicated local surrogate can be fitted, whereas the density-based formulation of TPE provides no natural trust-region mechanism for a local GP.
The overhead of fitting the global and the local models in every iteration is negligible for expensive black-box functions.

\subsection{Router and region builder}\label{sec:choice}

\begin{figure*}[t]
    \centering
    \begingroup
\definecolor{flowCEI}{HTML}{0173B2}%
\definecolor{flowINC}{HTML}{D55E00}%
\definecolor{flowFTR}{HTML}{029E73}%
\definecolor{flowSW}{HTML}{2B2B2B}%
\hyphenpenalty=10000\exhyphenpenalty=10000%
\begin{tikzpicture}[
    font=\sffamily\fontsize{7}{8.4}\selectfont,
    >={Stealth[length=1.7mm]},
    spine/.style={draw=black!55, rounded corners=1.5pt, fill=black!7, align=center, inner sep=1.5pt},
    spinesw/.style={spine, draw=flowSW, fill=flowSW, text=white},
    cell/.style={draw=black!30, fill=white, align=flush left, inner xsep=3pt, inner ysep=1.5pt, anchor=north west},
    shared/.style={cell, fill=black!7, draw=black!30},
    flow/.style={->, draw=black!75, line width=0.6pt},
    fb/.style={->, draw=black!65, line width=0.6pt, dashed},
    lab/.style={font=\sffamily\itshape\fontsize{6.5}{7.5}\selectfont, text=black!75},
]
\def\sw{2.3}\def\xa{2.48}\def\cg{0.10}
\pgfmathsetmacro{\cw}{(\linewidth/1cm-3.77)/3}%
\pgfmathsetmacro{\xb}{\xa+\cw+\cg}\pgfmathsetmacro{\xc}{\xa+2*\cw+2*\cg}\pgfmathsetmacro{\xe}{\xa+3*\cw+2*\cg}
\pgfmathsetmacro{\wone}{\cw}\pgfmathsetmacro{\wtwo}{2*\cw+\cg}\pgfmathsetmacro{\wthree}{3*\cw+2*\cg}
\newcommand{\row}[5]{%
  \node[#5, minimum width=\sw cm, text width=\sw cm-4pt, minimum height=#3 cm, anchor=north west]
    (#1) at (0,#2) {#4};}
\newcommand{\cellat}[6]{%
  \node[#5, minimum width=#4 cm, text width=#4 cm-6pt, minimum height=#3 cm] at (#1,#2) {#6};}
\newcommand{\flowbar}[4]{\draw[#4, line width=#3] (#1+0.01,#2) -- (#1+\cw-0.01,#2);}
\def\ha{0.46}\def\hb{0.78}\def\hc{1.08}
\def\yA{0.00}
\def\yB{-0.60}
\def\yC{-1.52}
\def\yD{-2.16}
\def\yE{-3.42}
\def\yF{-4.06}
\def\yG{-5.32}
\def\yH{-5.96}
\def\yI{-6.60}
\fill[black!13, rounded corners=2pt] (-0.07,\yD+0.09) rectangle (\xe+0.07,\yD-\hc-0.09);
\fill[black!13, rounded corners=2pt] (-0.07,\yF+0.09) rectangle (\xe+0.07,\yF-\hc-0.09);
\node[anchor=south, inner sep=1.5pt] at (\xa+0.5*\cw,0.12) {\textcolor{flowCEI}{\textbf{BOinG-cEI}}};
\node[anchor=south, inner sep=1.5pt] at (\xb+0.5*\cw,0.12) {\textcolor{flowINC}{\textbf{BOinG-inc}}};
\node[anchor=south, inner sep=1.5pt] at (\xc+0.5*\cw,0.12) {\textcolor{flowFTR}{\textbf{FuRBO-Tree}}};
\flowbar{\xa}{0.10}{1.6pt}{flowCEI}\flowbar{\xb}{0.10}{1.6pt}{flowINC}\flowbar{\xc}{0.10}{1.6pt}{flowFTR}
\row{init}{\yA}{\ha}{\textbf{Initial design}}{spine}
\cellat{\xa}{\yA}{\ha}{\wthree}{shared}{Sobol points; evaluate $f$ and $c_k$; sample set $\mathcal{S}$; best feasible point $\mathbf{x}_{\text{best}}$}

\row{glob}{\yB}{\hb}{\textbf{Global tree models}\\ $\mathcal{M}$, $\mathcal{C}_k$ on all of $\mathcal{S}$}{spine}
\cellat{\xa}{\yB}{\hb}{\wone}{cell}{RF $\mathcal{M}$ (objective),\\ one RF $\mathcal{C}_k$ per constraint}
\cellat{\xb}{\yB}{\hb}{\wone}{cell}{RF $\mathcal{M}$ (objective) only}
\cellat{\xc}{\yB}{\hb}{\wone}{cell}{GBT $\mathcal{M}$ and GBTs $\mathcal{C}_k$;\\ uncertainty: nearest-point distance}

\row{intl}{\yC}{\ha}{Random interleave}{spine, fill=white}
\cellat{\xa}{\yC}{\ha}{\wtwo}{cell}{with probability 0.05: a uniformly random configuration instead}
\cellat{\xc}{\yC}{\ha}{\wone}{cell}{none}

\row{rout}{\yD}{\hc}{\textbf{ROUTER}\\ branch $b$, centre $\mathbf{x}_g$}{spinesw}
\cellat{\xa}{\yD}{\hc}{\wone}{cell}{\textbf{cEI argmax}\\ $\mathbf{x}_g \leftarrow \arg\max_{\Omega} \text{cEI}(\mathbf{x};\mathcal{M},\mathcal{C}_k)$\\ $b \leftarrow$ branch of $\mathbf{x}_g$}
\cellat{\xb}{\yD}{\hc}{\wtwo}{cell}{\textbf{Thompson sampling (TS)}\\ $b \leftarrow$ Beta-Bernoulli draw over the branches in $\mathcal{S}$\\ $\mathbf{x}_g \leftarrow$ feasible-first incumbent of $b$ (success: it improved)}

\row{chk}{\yE}{\ha}{$|\mathcal{S}_b| < n_{\min}$\,?}{spine, fill=white}
\cellat{\xa}{\yE}{\ha}{\wone}{cell}{yes: $X_{\text{next}} \leftarrow \mathbf{x}_g$}
\cellat{\xb}{\yE}{\ha}{\wone}{cell}{yes: best of a pool in $b$ ($\mathcal{M}$)}
\cellat{\xc}{\yE}{\ha}{\wone}{cell}{yes: best of a pool in $b$ ($\mathcal{M}$, $\mathcal{C}_k$)}

\row{reg}{\yF}{\hc}{\textbf{REGION}\\ box $\mathcal{B}$ in branch $b$}{spinesw}
\cellat{\xa}{\yF}{\hc}{\wtwo}{cell}{\textbf{Forest partition}\\ $\mathcal{B} \leftarrow$ box of the splits of $\mathcal{M}$ around $\mathbf{x}_g$,\\ from the observations of branch $b$}
\cellat{\xc}{\yF}{\hc}{\wone}{cell}{\textbf{Inspectors} in $\|\mathbf{x}-\mathbf{x}_g\| \le \sqrt{d}/2$,\\ ranked feasible-first by $\mathcal{M}$, $\mathcal{C}_k$\\ $\mathcal{B} \leftarrow$ box of the best $P_\%$ and $\mathbf{x}_g$}

\row{loc}{\yG}{\ha}{\textbf{Local GPs} $\mathcal{G}$, $\mathcal{G}_k$}{spine}
\cellat{\xa}{\yG}{\ha}{\wthree}{shared}{fit on branch $b$ (Hamming distance for categoricals); $X_{\text{next}} \leftarrow \arg\max_{\mathbf{x}\in\mathcal{B}} \alpha(\mathbf{x};\mathcal{G},\mathcal{G}_k)$ \hfill \textit{shared code}}

\row{eval}{\yH}{\ha}{\textbf{Evaluation}}{spine, fill=black!20}
\cellat{\xa}{\yH}{\ha}{\wthree}{shared}{expensive simulation: $Y \leftarrow f(X_{\text{next}})$, $\Gamma \leftarrow c_k(X_{\text{next}})$}

\row{upd}{\yI}{\ha}{\textbf{Update}}{spine}
\cellat{\xa}{\yI}{\ha}{\wthree}{shared}{$\mathcal{S} \leftarrow \mathcal{S}\cup\{(X_{\text{next}},Y,\Gamma)\}$; refit $\mathcal{M}$, $\mathcal{C}_k$; update $\mathbf{x}_{\text{best}}$; with the TS router, also the posterior of $b$}
\foreach \y/\lw in {\yB/1.2pt, \yC/1.2pt, \yD/2.2pt, \yE/1.2pt, \yF/2.2pt}{
  \flowbar{\xa}{\y}{\lw}{flowCEI}\flowbar{\xb}{\y}{\lw}{flowINC}\flowbar{\xc}{\y}{\lw}{flowFTR}}
\draw[flow] (init) -- (glob);
\draw[flow] (glob) -- (intl);
\draw[flow] (intl) -- (rout);
\draw[flow] (rout) -- (chk);
\draw[flow] (chk) -- node[lab, right, inner sep=2.5pt] {no} (reg);
\draw[flow] (reg) -- (loc);
\draw[flow] (loc) -- (eval);
\draw[flow] (eval) -- (upd);
\draw[fb] (\xe,\yE-0.5*\ha) -- ++(0.22,0) |- (\xe,\yH-0.5*\ha);
\node[lab, rotate=-90, anchor=south, inner sep=1.5pt] at (\xe+0.22,{0.5*(\yE+\yH)-0.5*\ha}) {fallback};
\draw[flow] (upd.west) -- ++(-0.22,0) |- (glob.west);
\node[lab, rotate=90, anchor=south, inner sep=1.5pt] at (-0.22,{0.5*(\yB+\yI)-0.3}) {repeat until the budget is exhausted, then return $\mathbf{x}_{\text{best}}$};
\end{tikzpicture}
\endgroup
    \caption{BOinG-cEI, BOinG-inc and FuRBO-Tree as one loop. Left, the steps of the loop (\autoref{alg:merged}, Appendix~\ref{sec:settings}). Right, what each variant does in each step. The coloured bars mark the variants that a cell belongs to, and grey cells are shared by all three. The two dark rows are the switches, the router (cEI argmax or Thompson sampling, TS) and the region builder (forest partition or inspectors). If fewer than $n_{\min}$ observations share the branch $b$, no region is built and the fallback proposal is evaluated directly (dashed). The local stage is the same code in all three variants}
    \label{fig:flow_framework}
\end{figure*}
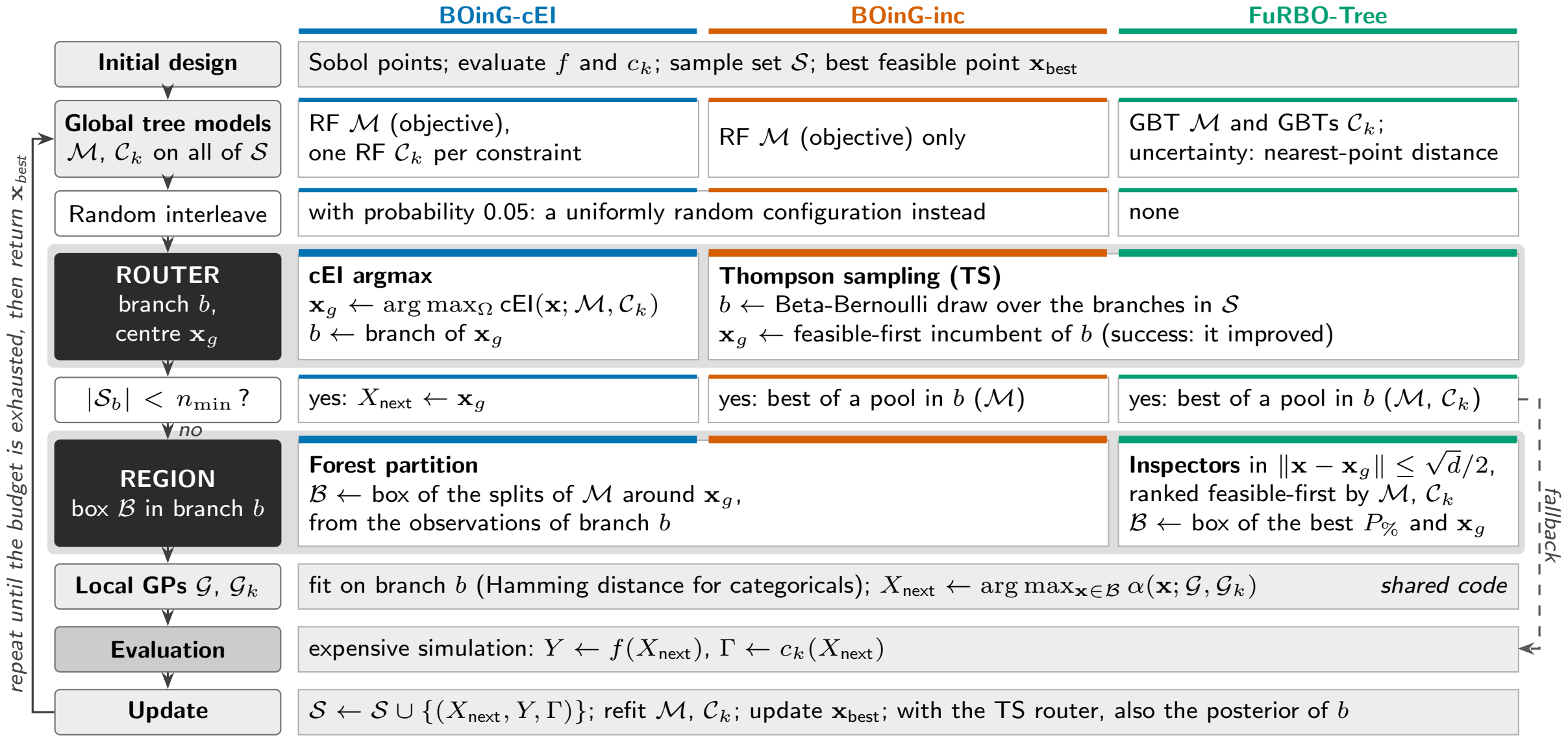

\begin{figure*}[t]
    \centering
    \includegraphics[width=\textwidth]{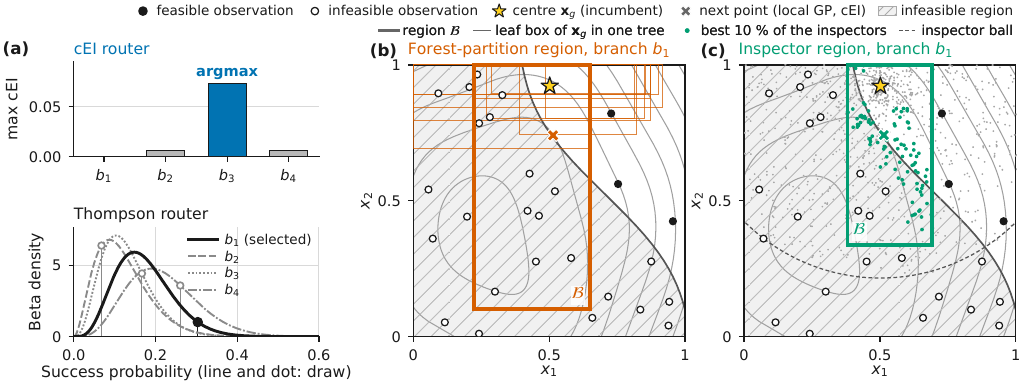}
    \caption{The two switches on a toy problem with four branches and two continuous variables (illustration computed with scikit-learn stand-ins of the models). (a) Router: maximum of the forest cEI in each branch with its argmax, $b_3$, and the Beta posteriors of the Thompson router with one draw each (dots) and the selected branch, $b_1$. (b) Forest-partition region in the branch selected by the Thompson router, around its incumbent: objective contours (grey), infeasible region (hatched), the leaf boxes of the centre in the ten trees (thin) and the region $\mathcal{B}$ (bold), which keeps at least $n_{\min}=10$ observations. (c) Inspector region in the same branch: inspectors in the ball of radius $\sqrt{d}/2$ around the incumbent, the best 10\% in the feasible-first ranking of the gradient-boosted trees, and their bounding box, of which 41\% is feasible, against 17\% of the partition box in (b). The cross is the point proposed by the local GP in each region}
    \label{fig:router_region}
\end{figure*}

The loop shared by the three variants is shown in \autoref{fig:flow_framework}, and its two switches are illustrated in \autoref{fig:router_region}.
In every iteration, global tree models are fitted on all observations, the router selects a branch $b$ of the conditional space and a centre, the region builder constructs a box $\mathcal{B}$ around that centre inside the branch, and a local GP with a cEI acquisition proposes the next design inside $\mathcal{B}$.
A branch is one combination of the categorical parents of a condition, the variables that switch other variables on or off.
If fewer than $n_{\min}$ observations share the branch, no region is built and a fallback proposal is evaluated directly.
The three variants share the code and the settings of the local stage, so the differences between them are due to the global stage; this separation is not exact, as FuRBO-Tree hands the local stage a somewhat larger fit set and does not use the random interleave of the other two.
The variants are combined in \autoref{alg:merged} and their settings listed in \autoref{tab:settings} (Appendix~\ref{sec:settings}), and \autoref{tab:opt_overview} compares them with the reference algorithms.

\subsection{BOinG-cEI: the baseline variant}\label{sec:baseline}

The original BOinG is posed for unconstrained problems, and its paper does not describe how the local GP treats categorical or conditional variables.
In BOinG-cEI, the global stage keeps the challenger selection of SMAC with a cEI, \autoref{eq:cEI}, in which the expected improvement of the forest is weighted by the probability of feasibility from one additional random forest per constraint.
As long as no feasible point has been observed, the acquisition reduces to a pure feasibility search.
The argmax of the cEI, $\mathbf{x}_g$, acts as router and as centre at the same time: the categorical parents are fixed to the values of $\mathbf{x}_g$, and the region is the forest partition around it.
The continuous variables and the plain categorical variables remain free for the local stage, which avoids a starved local subspace when the number of category combinations is large; the local GP compares the categories with a Hamming distance.

Penalised objectives generally need tuning to work efficiently \citep{coello_coello_theoretical_2002}, so the constraint values of every trial are recorded next to the objective, and each stage builds its own constraint models from them, random forests in the global stage and GPs in the local stage.
With a probability of $0.05$, an iteration proposes a uniformly random configuration instead, which replaces the default of $0.2$ of SMAC3 (\autoref{sec:rf}), deemed too wasteful for small budgets.
The LGPGA of the original BOinG is not used, as it adds considerable implementation complexity and as, without it, the local stage uses the same GP model as the GP reference, which makes the comparison fairer.
The local subspace may therefore propose less suitable candidates near its boundaries, and the sensitivity to $n_{\min}$, which sets the size of the subregion, is examined instead (\autoref{sec:feasibility_results}).

\subsection{BOinG-inc and FuRBO-Tree}\label{sec:routing}

In BOinG-cEI, a single mechanism decides which branch is worked in and where the subregion is centred; the two further variants separate these tasks.

BOinG-inc replaces the global acquisition search by a Beta-Bernoulli Thompson sampling router \citep{russo_tutorial_2020} over the branches that are present in the observations.
Every branch keeps a success record, in which an evaluation counts as a success if it improved the feasible-first incumbent of that branch, and the branch with the largest draw from the resulting Beta posteriors is served, which balances the exploitation of productive branches with the exploration of undersampled ones (\autoref{fig:router_region}a).
The subregion is the forest partition around the best feasible point of the chosen branch.

FuRBO-Tree, inspired by FuRBO \citep{ascia_feasibility-driven_2025}, keeps this router and the incumbent as centre but replaces the region builder.
A subregion derived from the splits of the forest can only describe the parts of the branch in which observations are already present (\autoref{fig:router_region}b).
In its place, inspector points in a ball around the incumbent are ranked feasible first by GBT surrogates of the objective and of each constraint, and the subregion is the smallest box that contains the incumbent and the best-ranked fraction $P_\%=10\%$ of the inspectors, the default of FuRBO (\autoref{fig:router_region}c).
In contrast to FuRBO, the radius of the ball is fixed at $\sqrt{d}/2$ in the normalised continuous variables and not adapted with success and failure counters; \citet{ascia_feasibility-driven_2025} found no difference between initial radii of 1.0 and 0.5 and a loss of performance below 0.5, and $\sqrt{d}/2$ is not smaller than 0.5 in any dimension.
FuRBO-Tree also has no restart: FuRBO and SCBO start again from a new space-filling design once their trust region has shrunk below a minimum size, whereas FuRBO-Tree, like the other methods of the comparison, continues from its observations until the budget is spent.
The global model of FuRBO-Tree only has to score the inspectors, a prediction task for which GBTs are well suited, and, as in ENTMOOT \citep{thebelt_entmoot_2021}, an uncertainty term driven by the distance to the nearest evaluated point ranks the inspectors in sparse regions.
The GBT models thus replace the global GP of FuRBO and handle categorical and conditional variables natively.

\begin{table*}[t]
    \centering
    \small
    \caption{Algorithms of the comparison: the three proposed variants, the three reference algorithms, and the baselines added on the conditional benchmarks (hierarchical GP) and on the constrained Ackley function (FuRBO, SCBO). RF random forest, GBT gradient-boosted trees, TS Thompson sampling, PoF probability of feasibility}
    \label{tab:opt_overview}
    \setlength{\tabcolsep}{4pt}
    \begin{tabular}{@{}p{2.5cm}p{3.1cm}p{2.6cm}p{3.3cm}p{3.3cm}@{}}
        \toprule
        \textbf{Algorithm} & \textbf{Surrogate model} & \textbf{Router / acquisition} & \textbf{Local region} & \textbf{Constraint handling} \\
        \midrule
        BOinG-cEI & RF, one RF per constraint; local GP & cEI argmax & Forest-partition box & cEI (RF PoF global, GP local) \\
        BOinG-inc & RF; local GP & Beta-Bernoulli TS & Forest-partition box on branch incumbent & Feasible-first branch incumbent; local cEI \\
        FuRBO-Tree & GBT, one GBT per constraint; local GP & Beta-Bernoulli TS & Box of best-ranked inspectors & Feasible-first ranking; local cEI \\
        \midrule
        GP (Optuna) \citep{noauthor_gp_sampler_nodate} & GP & cEI (log-EI $\times$ PoF) & -- & cEI \\
        SMAC (SMAC3) \citep{lindauer_smac3_2022} & RF & log-EI & -- & Penalty (set-up of this study) \\
        TPE (Optuna) \citep{noauthor_tpe_sampler_nodate} & Kernel density estimate & $l(\mathbf{x})/g(\mathbf{x})$ & -- & Feasible-first split (joint c-TPE) \\
        \midrule
        Hierarchical GP (SMT) \citep{saves_smt_2024} & GP, Alg-Kernel for the decreed variables & cEI & -- & cEI \\
        FuRBO \citep{ascia_feasibility-driven_2025} & GP, one GP per constraint & Constrained TS & Box of best-ranked inspectors around the best point & Feasible-first ranking; constrained TS \\
        SCBO \citep{eriksson_scalable_2021} & GP, one GP per constraint & Constrained TS & Box around the best point, resized on success and failure & Constrained TS \\
        \bottomrule
    \end{tabular}
\end{table*}

\section{Numerical experiments}\label{sec:problems}

\subsection{Reference algorithms}\label{sec:reference}

The three variants are compared against two tree-structured algorithms, TPE and SMAC, and against a GP, the reference surrogate for expensive functions with small evaluation budgets \citep{forrester_recent_2009}.
The default settings of the packages are kept unless stated otherwise (\autoref{tab:settings}), as hyperparameter tuning can alter the performance significantly \citep{snoek_practical_2012}.
TPE is the sampler of Optuna \citep{akiba_optuna_2019}, whose constrained form follows the feasibility rules of \citet{deb_efficient_2000} and is a joint-density form of c-TPE \citep{watanabe_optuna_2026, watanabe_c-tpe_2023}.
SMAC is run with SMAC3 \citep{lindauer_smac3_2022}, with the constraints added to the objective as a penalty, a choice of this study.
The GP is the GPSampler of Optuna \citep{noauthor_gp_sampler_nodate} with a cEI acquisition function.
This sampler expects a fixed number of design parameters and is omitted from the conditional benchmarks, a limitation of the sampler and not of GP models in general, so a hierarchical GP, the Kriging model of SMT 2.15 \citep{saves_smt_2024} with the Alg-Kernel for the decreed variables, is added there (Online Resource~1, Section~S6.3).
On the constrained Ackley function, the original FuRBO \citep{ascia_feasibility-driven_2025} and SCBO \citep{eriksson_scalable_2021} are added (Online Resource~1, Section~S6.2).
All methods start from the same scrambled Sobol points \citep{sobol_distribution_1967, owen_scrambling_1998}, with the same budgets and, unless stated otherwise, 30 seeds.

\subsection{Benchmark problems}\label{sec:benchmarks}

The benchmark problems of the main text are summarised in \autoref{tab:benchmark_ext}.
The unconstrained Ackley function, four classical engineering benchmarks (welded beam, spring, pressure vessel and speed reducer) and a continuous truss with 6, 11 and 29 dimensions are reported in Online Resource~1, Section~S1; their mean ranks enter the overall comparison of \autoref{sec:guide}.

\paragraph{Constrained Ackley}
The Ackley function has many local minima and one steep global optimum and is defined for any dimension \citep{surjanovic_virtual_2013}.
The constraints and the bounds $x_i\in [-5, 10]$ are those of \citet{eriksson_scalable_2021}:
\begin{align}
    g_1(\mathbf{x})&= \sum_{i=1}^d x_i \leq 0 \\
    g_2(\mathbf{x})&= ||\mathbf{x}||_2-5 \leq 0
\end{align}
In ten dimensions, a random sample is feasible with a probability of only $2.2\cdot10^{-5}$ \citep{eriksson_scalable_2021}, so the major challenge is finding the feasible region.
The problem is run in 5D, 10D and 15D, with 16 initial points in 5D and 32 in 10D and 15D, and a budget of 200 evaluations.

\paragraph{Goldstein function}
The Goldstein function is the synthetic conditional benchmark, a variable-size design problem with five continuous, four discrete and two dimensional variables and one constraint, which give eight sub-problems that would normally be optimised separately.
It is set up as by \citet{pelamatti_bayesian_2020}, with 104 initial samples and 104 further evaluations.
Its best known feasible value, $19.1515$ in the sub-problem $(3,1)$ of the dimensional variables, was obtained here: every combination of the dimensional and discrete variables was enumerated, and the objective was minimised over the active continuous variables of each with SLSQP under the constraint, from 64 scrambled Sobol starting points.

\paragraph{Conditional truss}
The truss follows the 10-bar truss of \citet{petrovic_comparison_2017}, which goes back to \citet{venkayya_design_1971}; the objective is its mass, under 26 constraints on the stress, the displacement and the buckling of the members (Online Resource~1, Section~S1.3.1).
The conditional space has three levels, the number of truss elements, a configuration with that number of elements that avoids mechanisms, and the continuous areas of that configuration, which gives 46 configurations with 6 to 10 design parameters.
Each run starts from 32 initial points and is performed up to 300 evaluations.

\begin{table}[t]
    \centering
    \small
    \caption{Benchmark problems of the main text; all are constrained. The crash-tube study has ten seeds, the other problems 30}
    \label{tab:benchmark_ext}
    \setlength{\tabcolsep}{3pt}
    \begin{tabular}{@{}p{1.6cm}p{2.5cm}p{2.7cm}@{}}
         \toprule
         \textbf{Problem} & \textbf{Purpose} & \textbf{Design space} \\
         \midrule
         Ackley & Search for feasibility, scaling with dimension & 5, 10, 15 continuous \\
         Goldstein & Routing, overlapping branches & 8 branches; 5 continuous, 4 discrete, 2 dimensional \\
         Conditional truss & Routing, separated branches & 46 branches; 6 to 10 continuous \\
         Crash-tube study & Simulation-based application, 80 problems & 7 continuous, 1 categorical \\
         \bottomrule
    \end{tabular}
\end{table}

\subsection{Crash-tube study}\label{sec:crash_problem}

\begin{figure*}[t]
    \centering
    \includegraphics[width=\textwidth]{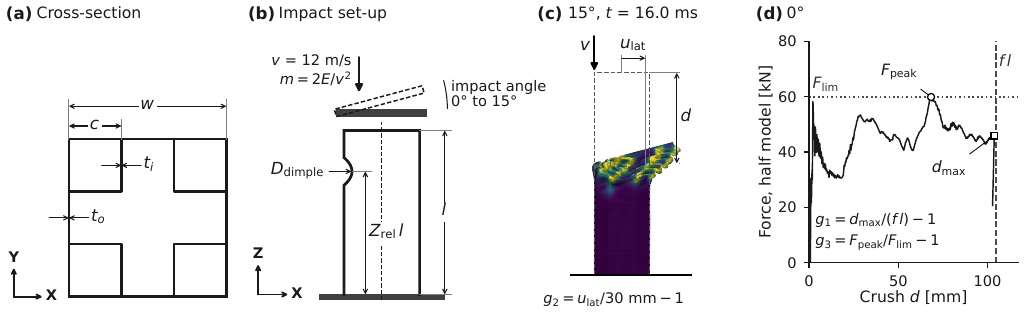}
    \caption{Crash tube. (a) Cross-section with the width $w$, the stiffener width $c$ and the thicknesses $t_o$ and $t_i$. (b) Impact set-up with the dimple trigger; the impactor plate is tilted by the impact angle. (c) Optimised tube under $15^\circ$ impact near the arrest of the impactor (side view, coloured by the effective plastic strain; undeformed outline dashed), with the crush $d$ and the lateral displacement of the tube tip $u_{\text{lat}}$. (d) Force on the impactor against the crush of the optimised tube under axial impact, with $F_{\text{peak}}$, $F_{\lim}$, $d_{\max}$ and $f\,l$; for this tube $F_{\text{peak}}=59.9$ kN and $d_{\max}=103.8$ mm against $f\,l=104.9$ mm, so both limits are active ($E=4.66$ kJ, $F_{\lim}=60$ kN, $f=0.45$)}
    \label{fig:crash_setup}
\end{figure*}

As an application, a column under impact is modelled, inspired by the struts in fuselages; a fuselage section would take several hours per evaluation \citep{waimer_crashworthiness_2025}, which rules out repeated runs.
The profile, inspired by \citet{kim_new_2002}, has a square outer perimeter with stiffeners that create four smaller squares in the corners, and a dimple acts as a trigger (\autoref{fig:crash_setup}a,b).
The design variables are seven continuous parameters, the length $l$, the width $w$, the stiffener width $c$, the outer and inner thicknesses $t_o$ and $t_i$ and the depth and position of the dimple, and the material, chosen between aluminium, steel and titanium.
The tube is modelled with GMSH and OpenRadioss; the design space and the finite element model are given in Appendix~\ref{app:crash_model}.

With a fixed impact, every design that stops the impactor absorbs the same energy, so its specific energy absorption depends only on its mass.
The study therefore minimises the mass $m$ of the tube for a given impact energy $E$, set by the mass of the impactor at a speed of 12 m/s.
For each energy, impact angle and constraint level, the problem reads
\begin{align}
    \min_{\mathbf{x} \in \Omega} \; & m(\mathbf{x}) \label{eq:crash_mass}\\
    \text{subject to} \;\; & g_1(\mathbf{x}) = \frac{d_{\text{max}}}{f\,l} - 1 \leq 0, \nonumber\\
    & g_2(\mathbf{x}) = \frac{u_{\text{lat}}}{30\ \text{mm}} - 1 \leq 0, \nonumber\\
    & g_3(\mathbf{x}) = \frac{F_{\text{peak}}}{F_{\lim}} - 1 \leq 0, \nonumber
\end{align}
with the crushing distance $d_{\text{max}}$, the lateral displacement of the tube tip $u_{\text{lat}}$ and the peak force $F_{\text{peak}}$ of the half model (\autoref{fig:crash_setup}c,d).
The first constraint limits the crushing distance to the fraction $f$ of the length, $g_2$ excludes designs that collapse by global bending instead of progressive folding, and $F_{\lim}$ represents the maximum load that may be transferred to the surrounding structure.

\begin{figure*}[t]
    \centering
    \begingroup
\definecolor{flowSW}{HTML}{2B2B2B}%
\hyphenpenalty=10000\exhyphenpenalty=10000%
\ifdim\linewidth<170mm \def\fcsfont{\sffamily\fontsize{6.5}{7.5}\selectfont}\def\lp{0.2646}%
\else \def\fcsfont{\sffamily\fontsize{7}{8.0}\selectfont}\def\lp{0.2822}\fi
\pgfmathsetmacro{\bw}{(\linewidth/1cm-0.91)/3}%
\begin{tikzpicture}[
    font=\fcsfont,
    >={Stealth[length=1.7mm]},
    stage/.style={draw=black!45, rounded corners=1.5pt, fill=white, align=flush left,
                  text width=\bw cm-6pt-0.8pt, inner sep=3pt, anchor=north west},
    gate/.style={stage, draw=flowSW, line width=0.9pt, fill=black!10},
    run/.style={stage, fill=black!16},
    badge/.style={circle, fill=black!60, text=white, inner sep=0pt, minimum size=0.31cm,
                  font=\sffamily\bfseries\fontsize{6.5}{7}\selectfont},
    gbadge/.style={badge, fill=flowSW},
    flow/.style={->, draw=black!75, line width=0.6pt},
    side/.style={->, draw=black!60, line width=0.6pt, dashed},
    lab/.style={font=\sffamily\itshape\fontsize{6.5}{7.5}\selectfont, text=black!75},
]
\pgfmathsetmacro{\dx}{\bw+0.455}\def\gap{0.33}
\newcommand{\ttl}[1]{\hspace{0.4cm}\textbf{#1}}
\newcommand{\stg}[8]{%
  \node[#1, text depth=(#5-1)*\lp cm+0.14cm] (#2) at (#3,#4) {#8};
  \node[#6] at ([xshift=0.25cm,yshift=-0.235cm]#2.north west) {#7};}
\def\ha{7}\def\hb{4}\def\hc{5}%
\pgfmathsetmacro{\yb}{-(0.54+(\ha-1)*\lp)-\gap}\pgfmathsetmacro{\yc}{\yb-(0.54+(\hb-1)*\lp)-\gap}
\stg{stage}{model}{0}{0}{\ha}{badge}{1}{\ttl{Design space and crash model}\\
    7 continuous variables and the material (steel, aluminium, titanium)\\
    OpenRadioss half model; impactor at 12 m/s, its mass sets the impact energy $E$}
\providecommand{\fidelityref}{Online Resource~1, Section~S3}%
\stg{gate}{fid}{\dx}{0}{\ha}{gbadge}{2}{\ttl{Fidelity study and gate} (\fidelityref)\\
    24 test designs at 1.5, 4.66 and 9.0 kJ, four angles; element size 1.0 to 3.0 mm, five mass-scaling settings\\
    Chosen: 2.0 mm, time step $2\cdot10^{-4}$ ms, median run time 0.76 h; finest-mesh failure mode in 87\% and 89\% of cases at $10^\circ$ and $15^\circ$}
\stg{stage}{prob}{2*\dx}{0}{\ha}{badge}{3}{\ttl{Problems:} $\min m(\mathbf{x})$ s.t.\ $g_1, g_2, g_3 \le 0$\\
    10 energies, 1.50 to 6.45 kJ\\
    $\times$ 4 angles ($0^\circ$, $5^\circ$, $10^\circ$, $15^\circ$)\\
    $\times$ 9 levels ($F_{\lim}\in\{40,60,80\}$ kN, $f\in\{0.30,0.45,0.60\}$)\\
    = 360 problems}
\stg{stage}{refdb}{2*\dx}{\yb}{\hb}{badge}{4}{\ttl{Reference database}\\
    Sobol sample, 512 designs per material, 1536 designs, at every energy and angle; reference: the lightest feasible design of each problem}
\stg{stage}{sel}{\dx}{\yb}{\hb}{badge}{5}{\ttl{Selection: 80 problems}\\
    central (60 kN, $0.45\,l$): 10 energies $\times$ 4 angles\\
    strict (40 kN, $0.45\,l$) and permissive (80 kN, $0.60\,l$): 10 energies $\times$ $0^\circ$ and $15^\circ$}
\stg{run}{runs}{0}{\yb}{\hb}{badge}{6}{\ttl{Optimisation runs}\\
    10 seeds per problem $\times$ 6 methods (GP, SMAC, TPE, BOinG-cEI, BOinG-inc, FuRBO-Tree)\\ Sobol initial design of 16 points, 100 evaluations}
\stg{gate}{chk}{0}{\yc}{\hc}{gbadge}{7}{\ttl{Failure and impossible-result checks}\\
    (\autoref{fig:flow_evaluation}) a failed simulation is infeasible, $g_1 = g_2 = g_3 = 1$, with the mass as objective}
\stg{stage}{ver}{\dx}{\yc}{\hc}{badge}{8}{\ttl{Verification}\\
    final best design of every run simulated again at 1.8 mm without mass scaling (1.8 mm meets all gate criteria at 3.4 times the run time)}
\stg{stage}{stat}{2*\dx}{\yc}{\hc}{badge}{9}{\ttl{Statistics} per constraint level\\
    block: one problem and one seed; mean ranks; best mass relative to the best known mass (10 without a feasible design); Friedman and Wilcoxon signed-rank tests, Holm correction}
\draw[flow] (model) -- (fid);\draw[flow] (fid) -- (prob);
\draw[flow] ([xshift=-1.2cm]prob.south) -- ([xshift=-1.2cm]refdb.north);
\draw[flow] (refdb) -- (sel);\draw[flow] (sel) -- (runs);
\draw[flow] (runs) -- (chk);
\draw[flow] (chk) -- (ver);\draw[flow] (ver) -- (stat);
\draw[side] ([xshift=1.2cm]refdb.south) -- ([xshift=1.2cm]stat.north);
\node[lab, anchor=east, inner sep=2pt] at ([xshift=1.15cm,yshift=-0.5*\gap cm]refdb.south) {best known mass};
\end{tikzpicture}
\endgroup
    \caption{Workflow of the crash-tube study. The fidelity study fixes the discretisation (Online Resource~1, Section~S3), and the reference database gives a reference mass for each problem (Online Resource~1, Section~S4). The six methods are run on 80 problems, and every simulation passes the checks of Appendix~\ref{sec:crash_evaluation} before its margins are used. The final designs are verified at 1.8 mm, and the statistics are taken per constraint level over blocks of one problem and one seed}
    \label{fig:flow_crash_study}
\end{figure*}
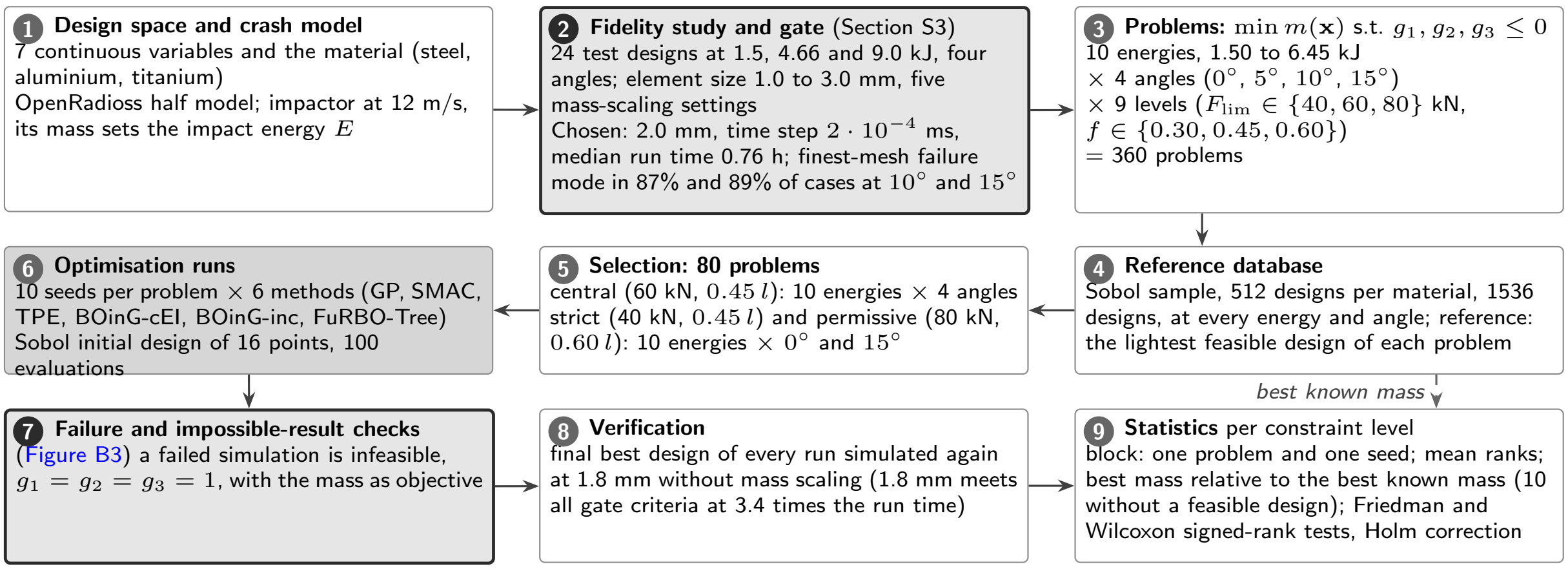

\begin{figure}[t]
    \centering
    \includegraphics[width=\linewidth]{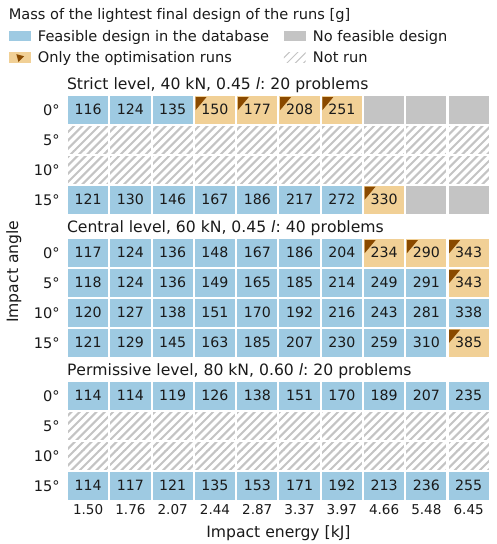}
    \caption{Problems of the crash-tube study: ten impact energies, four impact angles and three constraint levels, 80 problems run. Blue, the reference database has a feasible design. Orange with a corner mark, only the optimisation runs found one. Grey, neither did. Hatched, not run. Each number is the mass of the lightest final design of the 60 runs of that problem, in grams (full model)}
    \label{fig:crash_problem_matrix}
\end{figure}

The workflow of the study is shown in \autoref{fig:flow_crash_study}.
The ten impact energies increase in geometric steps with a ratio of 1.176 from 1.50 to 6.45 kJ.
Of the nine combinations of $F_{\lim}\in\{40,\,60,\,80\}$ kN and $f\in\{0.30,\,0.45,\,0.60\}$, three constraint levels are used: the strict level, $F_{\lim}=40$ kN and $f=0.45$, the central level, $60$ kN and $0.45$, and the permissive level, $80$ kN and $0.60$.
The central level is run at the impact angles $0^\circ$, $5^\circ$, $10^\circ$ and $15^\circ$ and gives the effect of the angle, and the other two levels are run at $0^\circ$ and $15^\circ$, which gives 80 problems (\autoref{fig:crash_problem_matrix}).
Each problem is run by the six methods with ten seeds, 16 initial points and a budget of 100 evaluations.
The reference mass of each problem is the lightest feasible design of a database of 1536 scrambled Sobol designs (Online Resource~1, Section~S4), and its best known mass is the lighter of this reference and the best run. In the database, a problem of the strict level has a median of 1 feasible design, against 88 at the central and 342 at the permissive level.

The discretisation follows from a fidelity study on 24 test designs (Online Resource~1, Section~S3): a mesh of 2.0 mm with nodal mass scaling to a time step of $2\cdot10^{-4}$ ms, with a median run time of 0.76 hours on one processor.
It meets the acceptance criteria except for the failure mode under oblique impact, which is that of the finest mesh in 87\% and 89\% of the cases at $10^\circ$ and $15^\circ$, a deviation that is accepted for the cost.
A mesh of 1.8 mm without mass scaling takes 3.4 times as long and is used to verify the final design of every run.
A simulation that stops on a solver error, violates the energy balance or gives a physically impossible result is a failed simulation, which enters every method as an infeasible evaluation with all three margins at 1 (Appendix~\ref{sec:crash_evaluation}).
Leaving failed simulations out of the fit instead made the GP propose the same failing design repeatedly, the known weakness of rejecting failed evaluations \citep{bussemaker_surrogate-based_2024}.
The check of impossible results matters for a fair comparison: of all stored simulations, seven from two nodes of the cluster give an impossible result, and one of them had been recorded as feasible and lighter than any other feasible design of its problem.
An optimiser seeks out such a corrupted simulation, as a light tube reported as feasible looks like the best design, so even a rare corruption can bias a comparison towards an infeasible optimum.

A conditional variant of the crash tube, in which a categorical variable switches the dimple trigger on or off and a crashworthiness objective is used, is reported in Online Resource~1, Section~S6.5.

\subsection{Performance metrics}\label{sec:metrics}

For each run, the best feasible objective value found so far is tracked against the number of evaluations.
The algorithms are ranked per seed on their best feasible objective, and the mean rank over the seeds, lower being better, allows a comparison that is independent of the objective scale.
The percentage of feasible trials shows how much of the budget an algorithm spends inside the feasible region.
The differences at the final checkpoint are tested with a Friedman test \citep{friedman_use_1937} over the methods, with the seeds as blocks, and with paired two-sided Wilcoxon signed-rank tests \citep{wilcoxon_individual_1945} of the method with the lowest mean rank against each other method, with the correction of \citet{holm_simple_1979}.
The Friedman test rejects equal performance on every problem of Table~S11 ($p<0.001$; Online Resource~1, Section~S2.1).
In the crash-tube study, a block is one problem and one seed of a constraint level, and the ranks and tests use the best mass relative to the best known mass of the problem, with a value of 10 for a run without a feasible design.

\section{Results and discussion}\label{sec:results}

The results are organised by the three questions of the comparison: how the region builder affects the search for feasibility (\autoref{sec:feasibility_results}), how the router affects the choice of the branch (\autoref{sec:routing_results}), and how the variants perform on the simulation-based application (\autoref{sec:crash_results}).
\autoref{sec:guide} combines all problems into a selection guide.
The per-problem tables and distributions are given in Online Resource~1, Section~S1.

\subsection{Finding feasibility: the region builder}\label{sec:feasibility_results}

\begin{figure*}[t]
    \centering
    \includegraphics[width=\textwidth]{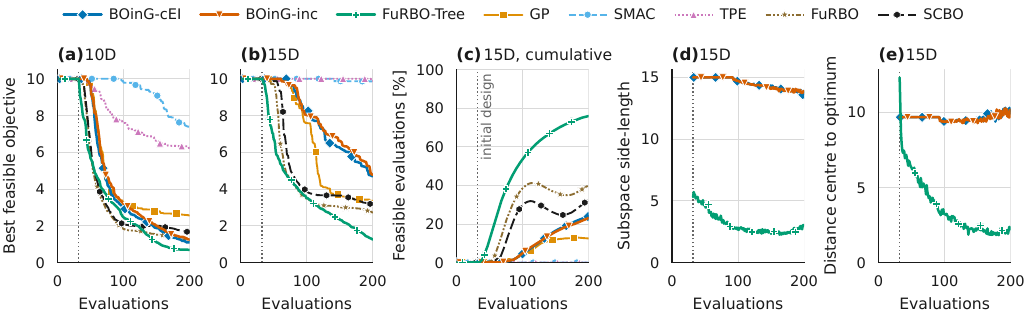}
    \caption{Constrained Ackley function, 30 seeds. Mean best feasible objective against the number of evaluations in 10D (a) and 15D (b), and cumulative share of feasible evaluations in 15D (c), with the original FuRBO and SCBO. Median over the seeds of the mean side-length of the subspace (d) and of the distance from its centre to the true optimum (e) in 15D, for the three proposed variants. The dotted line marks the end of the initial design of 32 points}
    \label{fig:feasibility}
\end{figure*}

On the constrained Ackley function, TPE and SMAC find no feasible point in at least half of the seeds in 15D, while all other methods are able to optimise the function (\autoref{fig:feasibility}a,b).
FuRBO-Tree finds feasibility much earlier than the other five methods of the main comparison in 10D and 15D and exploits the feasible region well in the later stages.
The two BOinG variants discover feasibility later but exploit it quickly once found; in 15D, however, they fall behind, with mean ranks of 3.08 and 3.23 against 2.97 for the GP and 1.30 for FuRBO-Tree, although the median of BOinG-cEI remains below that of the GP (2.76 against 3.45).
At 200 evaluations, FuRBO-Tree has spent 75.9\% of its budget inside the feasible region in 15D, against 24.0\% for BOinG-cEI and 12.5\% for the GP, and 63.1\%, 52.9\% and 21.1\% in 10D (\autoref{fig:feasibility}c).
In 5D, the BOinG variants pull ahead in the later stage (Online Resource~1, Section~S1.1.2).

The subspaces explain this behaviour (\autoref{fig:feasibility}d,e).
In the higher dimensions, the forest creates no meaningful splits within the domain, so the splits are mostly placed at the boundaries and the region of the BOinG variants stays large, the limitation that \citet{deng_searching_2021} anticipated for higher dimensions.
The local GP then lacks the data points near the boundary that would limit its variance, and the local stage also samples on the boundary; the LGPGA of the original BOinG addresses this deficiency \citep{deng_searching_2021} and is expected to improve the results, but not to close the gap to FuRBO-Tree, as the BOinG variants only diverge from the GP at around 100 evaluations.
In addition, the splits of the forest are made on the objective surrogate only, and not on the constraints, and a tree partition always depends on existing data points inside the region.
The inspectors of FuRBO-Tree bypass the partition: the region follows from their ranking on the constraint and objective surrogates and can therefore reach into parts of the space without observations (\autoref{fig:router_region}c).

Two added studies support this explanation.
First, in a rerun of BOinG-cEI, a larger minimum subspace of $n_{\min}=10d$ instead of $5d$ lowers its median final objective in 15D from 2.59 to 1.76 and nearly doubles its share of feasible evaluations, from 23.4\% to 45.5\% (Holm-corrected Wilcoxon $p<0.001$; Online Resource~1, Section~S6.1), but FuRBO-Tree still reaches a lower median of 1.32.
The default $n_{\min}=5d$ is thus too small for this problem, but a larger subspace alone does not close the gap.
Second, the original FuRBO and SCBO test whether the gain of FuRBO-Tree comes from the inspectors or from the tree surrogates (Online Resource~1, Section~S6.2).
FuRBO-Tree has the lowest mean rank of the eight methods, 2.00 in 10D and 1.50 in 15D, against 3.37 and 3.23 for FuRBO and 4.17 and 4.03 for SCBO, and it is significantly better than FuRBO ($p=0.030$ in 10D and $p<0.001$ in 15D).
In 15D, FuRBO reaches a median of 2.75 with 40.1\% feasible evaluations, against 1.32 and 75.9\% for FuRBO-Tree, in line with the difficulty that \citet{ascia_feasibility-driven_2025} report for high-dimensional, heavily constrained problems.
The inspector ranking on GP surrogates alone therefore does not give the results of FuRBO-Tree on this problem.

\subsection{Routing across branches: the router}\label{sec:routing_results}

\begin{figure*}[t]
    \centering
    \includegraphics[width=\textwidth]{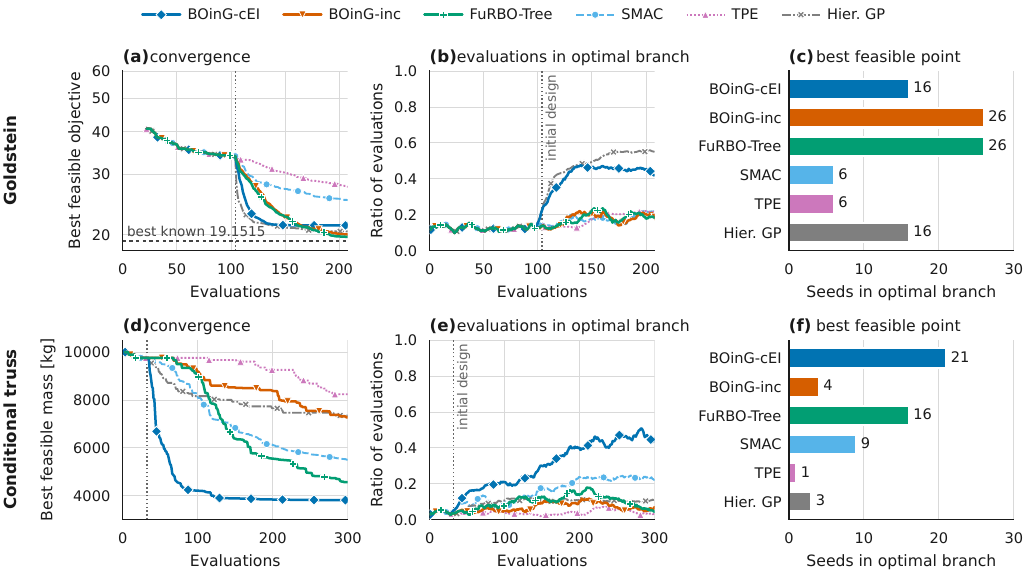}
    \caption{Routing on the Goldstein function (a to c, 208 evaluations) and on the conditional truss (d to f, 300 evaluations), 30 seeds, with the hierarchical GP. Mean best feasible objective (a, d), ratio of the evaluations inside the optimal branch, smoothed over 15 evaluations (b, e), and number of seeds whose best feasible point lies in the optimal branch (c, f). The dotted line marks the end of the initial design (104 and 32 points), and the dashed line in (a) the best known value; for the truss, the optimal branch is that of the best design found}
    \label{fig:routing}
\end{figure*}

The routing is tested on the Goldstein function, with eight sub-problems, and on the conditional truss, with 46 configurations (\autoref{fig:routing}).
SMAC and TPE are again the weakest methods on the Goldstein function.
BOinG-cEI converges quickly to just above the best known value of $19.1515$ and then stalls, whereas BOinG-inc and FuRBO-Tree progress more slowly and keep improving, without reaching a lower final median (19.413 and 19.271 against 19.155).
BOinG-cEI finds the best final value over all seeds, $19.152$, and also the worst, $27.439$, so it is the spread over the seeds that separates the variants on this benchmark.

The branch selection shows where that spread comes from.
BOinG-cEI places more than 40\% of its evaluations after the initial design in the optimal branch, more than the other tree-based methods (\autoref{fig:routing}b), but its best point lies in the optimal branch in only 16 of the 30 seeds, against 26 for both BOinG-inc and FuRBO-Tree (\autoref{fig:routing}c).
In BOinG-cEI, the branch is selected by the argmax of the cEI, and a single confident estimate is enough to keep the search inside one branch for the full run, the known behaviour of a greedy rule in a Bernoulli bandit, which can get stuck repeatedly applying a poor action \citep{russo_tutorial_2020}.
Thompson sampling keeps drawing from the posterior of every branch and spreads the evaluations across the sub-problems, so the ratio in the optimal branch stays low, but the correct basin is identified far more often.
The hierarchical GP, which also selects the next point by the maximum of the cEI, behaves like BOinG-cEI, with 49.6\% of its evaluations after the initial design in the optimal branch, against 43.2\%, and its best point in the correct basin in 16 of 30 seeds (Online Resource~1, Section~S6.3).

On the conditional truss, the picture reverses (\autoref{fig:routing}d to f).
BOinG-cEI converges fastest, finds the best design of $3793$ kg and reaches a median of 3806.40 kg, below the 3838.44 kg that \citet{petrovic_comparison_2017} report for a genetic algorithm under a weaker limit on the displacement (Online Resource~1, Section~S1.4).
It allocates the most evaluations to the optimal branch and now also has the most seeds whose best point lies in it, 21 of 30.
SMAC performs as well as FuRBO-Tree in the early stages, which shows that a random forest can be an effective router, but it cannot exploit the local landscape once the branch is fixed.
FuRBO-Tree only approaches the optimum of BOinG-cEI in the later stages, and BOinG-inc shows no reliable convergence: its region is split on the objective surrogate only and centred on the incumbent, so nothing in its loop drives the search towards feasibility, whereas BOinG-cEI samples the same kind of region with a constraint-aware cEI and FuRBO-Tree builds its region from a ranking that places feasibility first.
The ratio of FuRBO-Tree in the optimal branch rises up to roughly 200 evaluations and then falls back, and that of BOinG-inc stays low throughout, as the Thompson sampler is rewarded for the occurrence of an improvement and not for its size, so its posteriors equalise once no branch improves.

The hierarchical GP has no feasible design below the limit of 10000 in 7 of the 30 seeds, its median final objective of 6845.71 kg is well above that of BOinG-cEI ($p<0.001$), and its best feasible point lies in the optimal branch in 3 seeds.
It sees the 46 topologies as the levels of one categorical variable, between which the Gower kernel, with a single hyperparameter, makes no distinction \citep{saves_smt_2024}, whereas the tree-based methods can split on the number of elements first and then on the configuration.
The result does not depend on this representation: on the representation of the hierarchical GP, BOinG-cEI remains better in 29 of the 30 seeds ($p<0.001$), and the hierarchical GP with a continuous relaxation kernel also stays behind ($p<0.001$; Online Resource~1, Section~S6.4).

The two benchmarks differ in how separable their branches are.
In the Goldstein function, the feasible objective values of the sub-problems overlap over a large part of their range, which makes the optimal sub-problem hard to identify \citep{pelamatti_bayesian_2020}; BOinG-cEI cannot differentiate between the branches in the early iterations and locks on to the branch that looks most promising at that moment, the same risk that the sub-problem discarding of \citet{pelamatti_bayesian_2020} carries.
The Thompson-routed variants never lock on and end in the correct basin more often, although only FuRBO-Tree has a better mean rank than BOinG-cEI, and not significantly ($p=0.21$).
In the truss, one additional member adds a significant mass penalty, so the branches are well separated, the early evidence is informative enough for BOinG-cEI, and even for SMAC, to lock in on the correct branch, and the exploration of the other variants becomes a weakness.
\citet{pelamatti_bayesian_2020} draw the same contrast between the Goldstein function and a launch vehicle problem.

Neither router therefore dominates, and the two failure modes are complementary.
The cEI router is over-confident, because the random forest reports no uncertainty over the branch that would justify exploring the other branches \citep{shahriari_taking_2016}, and the Thompson router is under-confident, because its posterior tracks only whether a branch improved, and not by how much.
The forest would benefit from an uncertainty measure, and the Thompson sampler from a posterior that is aware of the objective.

\subsection{Crash-tube study}\label{sec:crash_results}

\begin{figure*}[t]
    \centering
    \includegraphics[width=\textwidth]{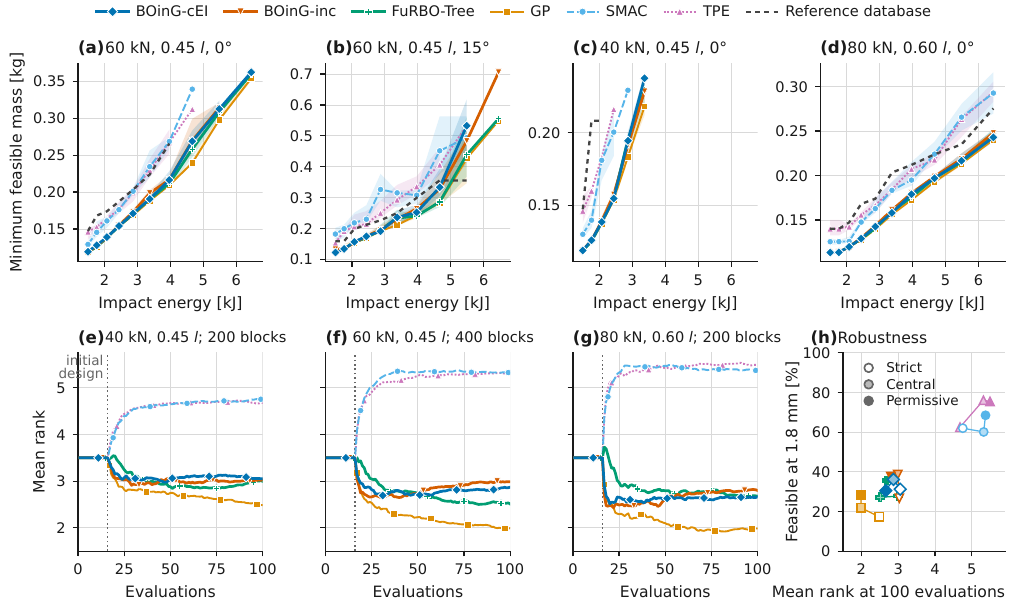}
    \caption{Crash-tube study, ten seeds. Minimum feasible mass after 100 evaluations against the impact energy, median (lines) and interquartile range (bands) over the seeds, with the lightest feasible design of the reference database (dashed), at the central level under axial impact (a) and at $15^\circ$ (b), and at the strict (c) and the permissive level (d) under axial impact; a method has no point where more than half of its seeds found no feasible design. Mean rank of the best feasible mass against the number of evaluations at the strict (e), central (f) and permissive level (g), over the blocks of one problem and one seed; the dotted line marks the end of the initial design. Share of the final designs that remain feasible at 1.8 mm without mass scaling against the mean rank at 100 evaluations (h), one point per method and constraint level (open markers strict, light central, filled permissive)}
    \label{fig:crash_results}
\end{figure*}

\paragraph{Ranking of the methods}
At the central constraint level, the GP has the lowest mean rank under every impact angle, between 1.85 and 2.31, followed by FuRBO-Tree and the two BOinG variants, with SMAC and TPE well behind (\autoref{fig:crash_results}; values per angle in Table~S15, Online Resource~1, Section~S5).
Over the 400 blocks of this level, the mean rank of the GP is 1.99, against 2.51 for FuRBO-Tree, 2.87 for BOinG-cEI, 2.99 for BOinG-inc and 5.32 for SMAC and TPE, and the GP is better than each other method ($p<0.001$).
The GP also leads over the 200 blocks of the strict and of the permissive level, with 2.48 and 1.99 against 3.00 to 3.06 and 2.67 to 2.80 for the three proposed variants, which lie close together there, and 4.68 to 4.75 and 5.37 to 5.49 for SMAC and TPE ($p<0.001$).
The median best mass of the GP at the central level lies between 1.021 and 1.062 times the best known mass of the problems of an angle, against 1.245 to 1.541 for SMAC and TPE.

The GP spends a larger share of its evaluations inside the feasible region than the tree-based variants, but with the crashworthiness objective of Online Resource~1, Section~S7 the order of these shares was the opposite, so the feasible share does not explain its lead.
The crash tube is a low-dimensional, mostly continuous problem without conditional variables, the class on which GP-based methods performed best in the benchmark of \citet{eggensperger_towards_2013}, with SMAC and TPE ahead on higher-dimensional conditional problems.
\citet{boursier_niutta_surrogate_2018} found a 4\% lighter design of an obliquely loaded crash tube with local Kriging models of the crushing and the global-buckling regions than with one global model; here, a single GP over the whole space leads the tree-based methods, which partition the space automatically.
With a conditional dimple trigger, the four model-based methods, the hierarchical GP included, cannot be separated statistically (mean ranks 2.50 to 2.77, Holm-corrected $p=1$; coarser discretisation and a different failure rule, Online Resource~1, Section~S6.5).

\paragraph{Feasibility at the strict level}
At the strict level, finding a feasible design is the main difficulty: only 15 of the 20 problems have a feasible design, five of them only from the optimisation runs (\autoref{fig:crash_problem_matrix}).
The GP finds a feasible design in 61 and 72 of its 100 runs at the two angles, at least as often as any other method, and spends 10.1\% and 10.6\% of its evaluations inside the feasible region, against 5.3\% to 6.5\% for the tree-based variants.
FuRBO-Tree, which leads the search for feasibility on the constrained 15D Ackley function, has no such lead on the crash tube.
Its lead in a continuous, 15-dimensional space thus does not carry over to this eight-dimensional mixed space.
One possible reason is the missing restart (\autoref{sec:routing}): the region of FuRBO-Tree stays centred on the incumbent, and a search that has settled in a poor or infeasible basin is not sent back to a new global design, as in FuRBO and SCBO. On the constrained Ackley function, whose constraints are simple, this has no visible cost, but whether a restart would help on the crash tube was not tested.

\begin{figure*}[t]
    \centering
    \includegraphics[width=0.95\textwidth]{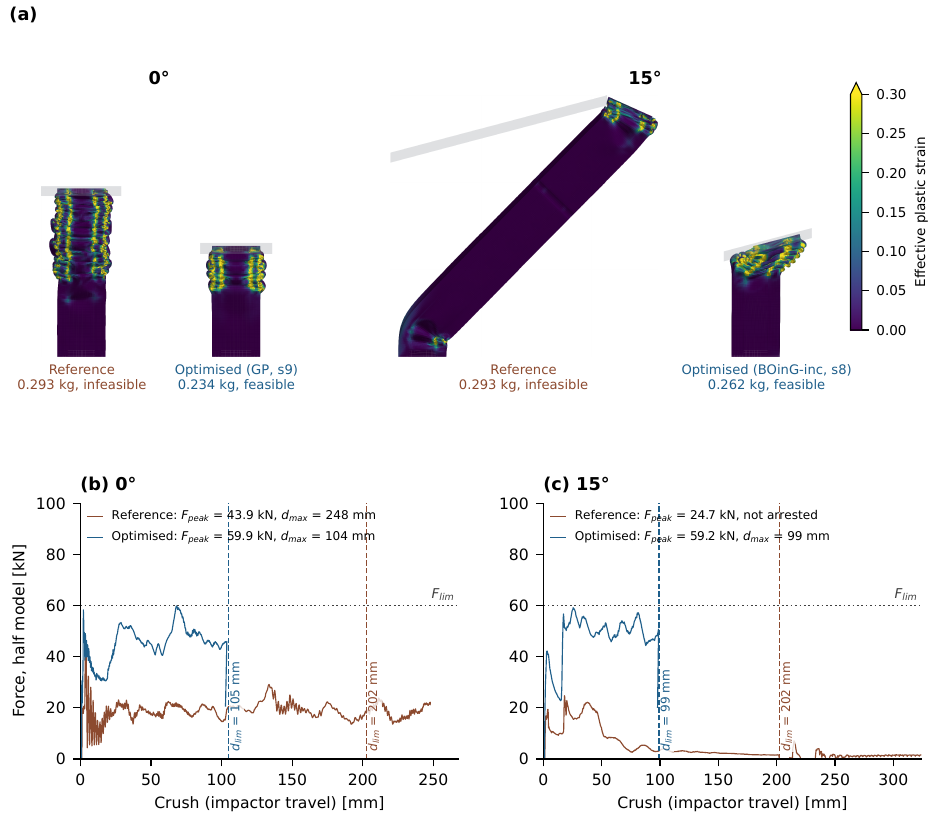}
    \caption{Reference and optimised tubes at $E=4.66$ kJ, $F_{\lim}=60$ kN and $f=0.45$, under axial ($0^\circ$) and oblique ($15^\circ$) impact. (a) Deformed tubes at the end of the impact, at one scale, coloured by the effective plastic strain (half model mirrored); the reference under $15^\circ$ is shown when its crushing distance reaches $f\,l$. (b, c) Force on the impactor (half model) against its displacement, with $F_{\lim}$ (dotted) and $f\,l$ of each design (dashed). The reference tube (aluminium, $l=450$ mm, longer than the design space, 0.293 kg) stops the impactor at $0^\circ$ after 248 mm, beyond $f\,l=202.5$ mm ($g_1=0.22$), and bends globally at $15^\circ$ without stopping it. The optimised designs, the lightest final designs that are feasible at 2.0 mm and at 1.8 mm, 0.234 kg at $0^\circ$ (GP) and 0.262 kg at $15^\circ$ (BOinG-inc), reach $F_{\text{peak}}=59.9$ and 59.2 kN and $d_{\text{max}}=104$ and 99 mm ($g_1=-0.010$ and $-0.005$, $g_3=-0.002$ and $-0.013$)}
    \label{fig:crash_reference_vs_optimised}
\end{figure*}

\paragraph{Optimised designs}
The runs find lighter designs than the reference database: the median best mass of the GP is 0.808 of the lightest feasible design of the database at the central level, and the runs find feasible designs in the five problems of this level in which the database has none.
The minimum mass grows with the energy from 0.117 kg at 1.50 kJ to 0.343 kg at 6.45 kJ under axial impact, and to 0.385 kg at $15^\circ$.
The lightest designs are short and narrow aluminium tubes whose length and wall thicknesses grow with the energy, with titanium in six of the 75 problems with a feasible design, all at $10^\circ$ or $15^\circ$ and at 3.37 kJ or more (Online Resource~1, Section~S5).
In 38 of the 40 problems of the central level, the lightest design lies on the limit of the crushing distance, and in the other two on the limit of the peak force.
The optimised tubes at $E=4.66$ kJ fold progressively and stop the impactor with a peak force within 1.3\% of $F_{\lim}$ and a crushing distance within 1.1\% of $f\,l$, so both limits are active, whereas a heavier reference tube exceeds $f\,l$ under axial impact and bends globally under oblique impact (\autoref{fig:crash_reference_vs_optimised}).

\paragraph{Verification at a finer discretisation}
As the lightest designs lie on the limit of the crushing distance, many of them become infeasible at the finer discretisation.
The crushing distance grows at the finer mesh, and the median of $g_1$ of the final designs of the GP rises by 0.024.
At 1.8 mm without mass scaling, between 18\% and 24\% of the final designs of the GP at the central level remain feasible, against 24\% to 47\% for the three tree-based variants and 52\% to 83\% for SMAC and TPE, and the same shift holds at the other two levels: pooled over the angles of a level, 17.3\% to 28.5\% of the final GP designs remain feasible, against 26.7\% to 38.6\% for the tree-based variants and 60.1\% to 76.1\% for SMAC and TPE (\autoref{fig:crash_results}h).
Of the lightest designs of the 75 problems with a feasible design, only 7 remain feasible at 1.8 mm.
At every level, the GP has the best rank and the lowest share, and SMAC and TPE the worst ranks and the highest shares.
Such a shift is to be expected for an optimum on a constraint boundary, as the fidelity study shows no mesh-independent result in the range of element sizes that can be computed: the fold pattern changes between meshes, and the 90th percentile of the error of $d_{\text{max}}$ stays between 10\% and 11\% from 1.8 mm down to 1.0 mm (Online Resource~1, Section~S3), of the order of the 1 to 10\% numerical noise that \citet{duddeck_multidisciplinary_2008} reports for crash simulations of car bodies; here it comes from the discretisation, as repeated simulations agree to within $4\cdot10^{-16}$.
The methods are therefore compared at the discretisation of the optimisation, and an optimised design has to be checked at a finer discretisation, before it is used.

\subsection{Overall comparison and selection guide}\label{sec:guide}

\begin{figure}[t]
    \centering
    \includegraphics[width=\linewidth]{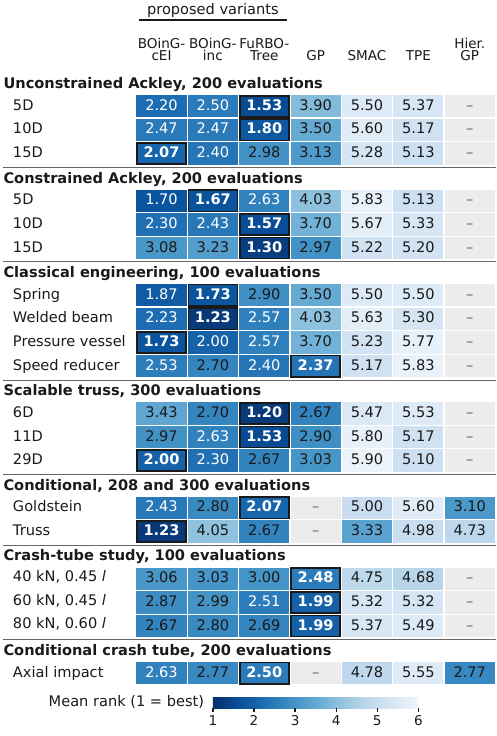}
    \caption{Mean rank at the final checkpoint of every method on every problem (1 is best; 30 seeds, ten in the crash-tube study). The lowest rank per row is framed, and a dash denotes a method that is not run on the problem. The conditional rows and the conditional crash tube are ranked over six methods, with the hierarchical GP, and the rows of the crash-tube study over the blocks of one problem and one seed, 400 at the central level and 200 at the other two}
    \label{fig:rank_heatmap}
\end{figure}

The final mean rank of every method on every problem is shown in \autoref{fig:rank_heatmap} (values in Table~S12, Online Resource~1, Section~S2.1).
The three proposed variants rank ahead of SMAC and TPE on every problem, except that BOinG-inc ranks behind SMAC on the conditional truss, consistent with the local GP supplying the exploitation that a forest lacks.
On the 16 problems outside the crash-tube study, a proposed variant has the lowest mean rank on all but the speed reducer, where the GP (2.37) is not significantly ahead of FuRBO-Tree and BOinG-cEI, and on three of the four classical engineering benchmarks a BOinG variant is significantly better than the GP ($p<0.001$).
On the benchmarks, BOinG-cEI is the most robust of the variants, as it alone builds its region from a global acquisition and can therefore still relocate it; FuRBO-Tree is significantly better on the highly constrained synthetic problems but degrades once the feasible region has been found, and BOinG-inc shows no reliable convergence on the conditional truss.
On the crash-tube study, the GP has the lowest mean rank at every constraint level.

\begin{figure}[t]
    \centering
    \includegraphics[width=\linewidth]{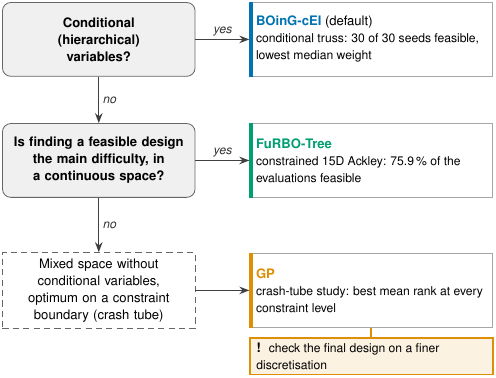}
    \caption{Selection guide. Each recommendation is given with the result that it rests on; the final design of the GP has to be checked at a finer discretisation}
    \label{fig:selection_guide}
\end{figure}

These results give the selection guide of \autoref{fig:selection_guide}.
BOinG-cEI is recommended as the default for constrained, conditional problems, FuRBO-Tree when finding feasibility in a continuous space is the main difficulty, and the GP for a mixed space without conditional variables whose optimum lies on a constraint boundary, as in the crash tube, provided that its final designs are checked at a finer discretisation.
This division agrees with the benchmark of \citet{eggensperger_towards_2013}, and on the conditional truss SMAC also ranks ahead of the hierarchical GP (3.33 against 4.73), which is significantly behind the best variant only on that problem.
The recommendation for the GP rests on one crash tube, and whether it carries over to other crash structures is not tested here.

The cost of the optimiser itself also differs: the fit of a GP scales with $\mathcal{O}(N^3)$ \citep[p.~6]{rasmussen_gaussian_2008}, whereas with the subspace of the forest the wall-clock cost per iteration of the three variants stays nearly flat on the constrained 5D Ackley function, while that of the GP grows with the number of evaluations (Online Resource~1, Section~S2.2).

Two limitations of the proposed variants are suggested by these results, although the present tests do not isolate them.
The first is the lack of an uncertainty measure driven by the model itself, as the variance follows from the agreement within the forest or from a distance-based proxy.
The second is that the forest partition is built on the objective surrogate alone, which may explain its lower reliability on highly constrained problems, where FuRBO-Tree, which also uses the constraint models, ranks first on the synthetic problems.

\section{Conclusions}\label{sec:conclusions}

This work examined whether tree-based surrogate models can efficiently identify and exploit feasible regions within a mixed-discrete, conditional design space at a limited evaluation budget.
A constrained and conditional extension of BOinG, which combines global tree models with a local GP, was decomposed into a router and a region builder, and three variants, BOinG-cEI, BOinG-inc and FuRBO-Tree, were compared with a GP, SMAC, TPE, a hierarchical GP, FuRBO and SCBO on synthetic and structural benchmarks and on a crash-tube study of 80 problems.
The main conclusions are the following.
\begin{enumerate}
    \item \emph{On the constrained Ackley function, the region builder decides how fast feasibility is found.} A region from the forest partition needs observations inside it and splits on the objective only; on the constrained 15D Ackley function, BOinG-cEI spends 24.0\% of its evaluations inside the feasible region. A region from inspectors ranked feasible first by gradient-boosted trees reaches 75.9\%; a larger forest subregion ($n_{\min}=10d$, 45.5\%) or inspectors on GP surrogates (FuRBO, 40.1\%) explain only part of this gain.
    \item \emph{Neither router dominates.} On the overlapping branches of the Goldstein function, the greedy cEI router locks on to one branch and ends in the optimal branch in 16 of 30 seeds, against 26 for Thompson sampling; on the well-separated branches of the conditional truss, the same lock-on makes BOinG-cEI the best method, with a feasible design in all 30 seeds, against 23 for a hierarchical GP.
    \item \emph{A local GP supplies the exploitation that tree models lack.} The proposed variants rank ahead of SMAC and TPE on all problems but one, and outside the crash-tube study a proposed variant has the lowest mean rank on all problems but one.
    \item \emph{On the crash tube, a mixed space without conditional variables, the GP is the best choice.} It has the lowest mean rank at every constraint level (1.99 against 2.51 for FuRBO-Tree at the central level) and finds feasible designs at the strict level at least as often as the tree-based variants.
    \item \emph{The best-converged crash designs are the least robust to the discretisation.} The lightest designs lie on the crushing-distance limit in 38 of the 40 problems of the central level, and only 13\% to 35\% of the final GP designs remain feasible at a finer discretisation, against 23\% to 47\% for the tree-based variants. Rankings hold at the discretisation of the optimisation, and optimised designs need a check at a finer one.
\end{enumerate}
BOinG-cEI is therefore recommended for constrained, conditional problems, FuRBO-Tree when finding feasibility in a continuous space is the main difficulty, and the GP for a mixed space without conditional variables whose optimum lies on a constraint boundary, as in the crash tube.

Three directions follow.
First, the uncertainty of the global model should follow from the ensemble itself rather than from a tuned distance, and the Thompson router should use a posterior that is aware of the size of the improvements.
Secondly, the region should resize adaptively with the confidence of the tree predictions and take the constraint models into account.
Lastly, standardised engineering benchmarks with mixed-discrete or conditional variables are needed, as most benchmarks in structural optimisation are fully continuous, which suits the GP used as the standard.

\backmatter

\bmhead{Supplementary Information}
Online Resource~1 (PDF) contains the benchmark problems with their per-benchmark results (Section~S1), the statistical tests and the computational cost (Section~S2), the fidelity study of the crash model (Section~S3), the reference database of the crash-tube study (Section~S4), further results of that study (Section~S5), the added studies (Section~S6) and the crash tube with the crashworthiness objective (Section~S7). Sections, figures and tables with a number that starts with S are those of Online Resource~1.
Online Resources~2 to 11 are videos. Online Resource~2 shows the three proposed variants at work on a two-dimensional constrained problem (\autoref{sec:method}). Online Resources~3 to 5 animate Figs.~\ref{fig:feasibility}, \ref{fig:rank_heatmap} and \ref{fig:crash_results} against the evaluation budget. Online Resources~6 and 7 show the crash simulations of the reference and the optimised tube (\autoref{fig:crash_reference_vs_optimised}), Online Resource~8 the failure modes (\autoref{fig:crash_failure_modes}), Online Resources~9 and 10 the lightest designs per constraint level and impact energy (Figures~S17 and S18), and Online Resource~11 the mesh series of the fidelity study (Figure~S12).

\section*{Statements and Declarations}

\bmhead{Competing interests}
The authors have no competing interests to declare that are relevant to the content of this article.

\bmhead{Funding}
This research is conducted within the research and innovation programme Luchtvaart in Transitie, which is co-funded by the Dutch National Growth Fund. It is part of the `H2Crash' project, and part of The CrashProof Knowledge Centre \citep{CrashProofLab}.

\bmhead{Data and code availability}
The dataset of this study \citep{vanderwee_dataset_2026} is openly available at \url{https://doi.org/10.5281/zenodo.24188756}. It contains the code of BOinG-cEI, BOinG-inc and FuRBO-Tree, the benchmark and crash-tube scripts, the scripts of the runs and analyses, the benchmark results, the crash simulation outputs, the scripts to generate the figures and tables, and the animations of the Online Resources.

\bmhead{Author contributions}
Tom van der Wee: Methodology, Software, Validation, Formal analysis, Investigation, Writing – original draft. Raluca-Ioana Ciobotia: Supervision, Investigation, Data curation, Writing – review \& editing. Saullo G. P. Castro: Conceptualisation, Supervision, Data curation, Writing – review \& editing.

\bmhead{ORCID}
Tom van der Wee: 0009-0006-6437-6826; Raluca-Ioana Ciobotia: 0009-0004-7949-744X; Saullo G. P. Castro: 0000-0001-9711-0991.

\section*{Replication of results}\label{sec:replication}
The results can be reproduced with the dataset of this study \citep{vanderwee_dataset_2026}, which contains the code of the three variants, built on SMAC3, the benchmark and crash-tube scripts, and the scripts of the analysis.
The runs use Python with Optuna 4.7.0, SMAC3 2.3.1 with pyrfr 0.9.0, LightGBM 4.7.0, PyTorch 2.10.0, pyfe3d 0.6.2 for the truss models, GMSH 4.15.2 and OpenRadioss 2026 (release latest-20260520) for the crash tube of Online Resource~1, Section~S7.
The other crash runs use release latest-20260615 on a Linux cluster, which gives the same results as release latest-20260520 there; six designs of the runs of Online Resource~1, Section~S7, simulated again, agree with their original results within 0.07\%.
The added baselines use SMT 2.15.0 for the hierarchical GP, and BoTorch 0.18.1 and GPyTorch 1.15.2 with the code of \citet{ascia_feasibility-driven_2025} for FuRBO and SCBO.
Each run is seeded with its seed number, 1 to 30 or 1 to 10 in the crash study, which also fixes its Sobol initial design; on the crash tube of Online Resource~1, Section~S7, seeds 11 to 30 were added on a Linux cluster.
In a check, rerunning a seed with the same package versions reproduced the GP and FuRBO-Tree runs without any difference, whereas the runs of the methods that use the random forest of pyrfr (SMAC, BOinG-cEI and BOinG-inc) changed with the build of that library.
On a Linux cluster with the same package versions, the runs of the GP, FuRBO-Tree, SMAC, BOinG-cEI and BOinG-inc differed from the first model-based evaluations on, and the runs of one seed also differed between the processor types of the cluster.
The runs are therefore reproducible in distribution, but not trial by trial.
The archived results are part of the same dataset.
The default settings of all optimisers are given in \autoref{tab:settings}.

\begin{appendices}

\section{Default settings of the optimisers and merged algorithm}\label{sec:settings}

For all algorithms, the default settings of their respective packages are maintained, unless stated otherwise, and the high-level settings are summarised in \autoref{tab:settings}.

\begin{table*}[!tp]
  \centering
  \small
  \caption{Main settings of each optimiser}
  \label{tab:settings}
  \begin{tabular}{@{}p{0.24\textwidth}p{0.70\textwidth}@{}}
  \toprule
  \multicolumn{2}{@{}l}{\textbf{GP}} \\
  \midrule
  Kernel & Mat\'ern 5/2, ARD lengthscales; Hamming distance for categoricals \\
  Acquisition & log-EI (logarithm of the EI) $\times$ feasibility probability (one GP per constraint) \\
  Maximiser & 2{,}048 random samples $+$ 10 L-BFGS-B local searches \\
  \midrule

  \multicolumn{2}{@{}l}{\textbf{TPE}} \\
  \midrule
  Good/bad split & $\gamma(n) = \min\!\bigl(25,\, \lceil 0.75\sqrt{n}\rceil\bigr)$, set here (not the Optuna default) \\
  Trial weights & newest 25 equal, older linearly decayed \\
  Candidates & 24 per iteration \\
  Densities & univariate\\
  \midrule

  \multicolumn{2}{@{}l}{\textbf{SMAC}} \\
  \midrule
  Surrogate & random forest: 10 trees, unlimited depth, all features per split \\
  Acquisition & log-EI (EI of the log-transformed cost) \citep{lindauer_smac3_2022}; 10{,}000 random samples $+$ 10 local searches \\
  Random interleave & 20\% \\
  Constraints & penalised objective \\
  \midrule

  \multicolumn{2}{@{}l}{\textbf{BOinG-cEI}} \\
  \midrule
  Global surrogate & random forest: 10 trees, $5/6$ features per split; one forest per constraint \\
  Global acquisition & EI $\times$ feasibility probability; 1{,}000 random samples $+$ 5 local searches \\
  Random interleave & 5\% \\
  Local region & forest-partition box: $\geq 5$ points per active dimension, min.\ width 0.05 \\
  Local stage & constrained GP (as GP above), fitted on $\max(5\,d_A,\ \text{points in box})$ points; 1 proposal per iteration, inside the box \\
  \midrule

  \multicolumn{2}{@{}l}{\textbf{BOinG-inc}} \\
  \midrule
  Global surrogate & random forest: 10 trees, $5/6$ features per split, on the objective only; the constraints enter through the feasible-first branch incumbent and the local stage \\
  Branch router & Thompson sampling, Beta$(1,1)$ prior \citep{russo_tutorial_2020}; success $=$ $>\!0.1\%$ improvement\\
  Random interleave & 5\% \\
  Local stage & constrained GP (as GP above), fitted on $\max(5\,d_A,\ \text{points in box})$ points; 1 proposal per iteration, inside the box \\
  \midrule

  \multicolumn{2}{@{}l}{\textbf{FuRBO-Tree}} \\
  \midrule
  Global surrogate & gradient-boosted trees: 400 trees, depth 3, $\leq 5$ leaves; one ensemble per constraint \\
  Exploration & score $\hat\mu - \kappa\alpha$, $\kappa = 1.96$; $\alpha$ = L1 distance to nearest evaluation in the unit-scaled inputs, capped at a fixed $\zeta = 0.5$ on the standardised objective (ENTMOOT caps $\alpha$ at $\zeta$ times the variance of the observed objective and standardises the inputs, \citealp{thebelt_entmoot_2021}) \\
  Branch router & Thompson sampling, Beta$(1,1)$ prior \citep{russo_tutorial_2020}; success $=$ $>\!0.1\%$ improvement \\
  Local region & 1{,}000 samples ranked feasible-first; box of the best 10\%, min.\ width 0.05 \\
  Random interleave & none \\
  Restart & none (inspector radius fixed at $\sqrt{d}/2$) \\
  Local stage & constrained GP (as GP above), fitted on $\max(5\,d_A,\ \text{points in box})$ points; 1 proposal per iteration, inside the box\\
  \bottomrule
  \end{tabular}
\end{table*}

\begin{algorithm*}[t]
\caption{BOinG-cEI, BOinG-inc and FuRBO-Tree in one loop. The switch \textsc{router} $\in \{\text{cEI}, \text{TS}\}$ selects the cEI argmax or the Thompson sampling router, and the switch \textsc{region} $\in \{\text{partition}, \text{inspectors}\}$ selects the tree-partition subspace or the inspector-based subspace. BOinG-cEI is (cEI, partition), BOinG-inc is (TS, partition) and FuRBO-Tree is (TS, inspectors), with GBT global models}
\label{alg:merged}
\begin{algorithmic}[1]
\Require Sample set $\mathcal{S} = \emptyset$, global surrogate models $(\mathcal{M}, \mathcal{C}_k)$, search space $\Omega$, switches \textsc{router} and \textsc{region}, inspector percentage $P_\%$, exploration weight $\kappa$, local GPs $(\mathcal{G}, \mathcal{G}_k)$, objective $f$, constraints $c_k$
\State Evaluate initial design, update $\mathcal{S}$, train $(\mathcal{M}, \mathcal{C}_k)$
\State $\mathbf{x}_{\text{best}} \leftarrow \arg\min_{\mathbf{x} \in \mathcal{S}} \{f(\mathbf{x}) : c_k(\mathbf{x}) \le 0 \;\forall k\}$ \Comment{Initialize best feasible}
\While{Optimization Budget Not Exhausted}
    \If{\textsc{router} $=$ cEI}
        \State $\mathbf{x}_g \leftarrow \arg\max_{\mathbf{x} \in \Omega} \text{cEI}(\mathbf{x}; \mathcal{M}, \mathcal{C}_k)$ \Comment{Global search over $\Omega$}
        \State $b \leftarrow$ branch of $\mathbf{x}_g$ \Comment{Parents fixed by the challenger}
    \Else
        \State $b \leftarrow \text{ThompsonSample}(\text{branches of } \mathcal{S})$ \Comment{Route to an observed branch}
        \State $\mathbf{x}_g \leftarrow \arg\min_{\mathbf{x} \in \mathcal{S}_b} \{f(\mathbf{x}) : c_k(\mathbf{x}) \le 0 \;\forall k\}$ \Comment{Branch incumbent (observation)}
    \EndIf
    \If{$|\mathcal{S}_b| < n_{\min}$} \Comment{Check local sample size}
        \If{\textsc{router} $=$ cEI}
            \State $X_{\text{next}} \leftarrow \mathbf{x}_g$ \Comment{Fallback: Global evaluation}
        \Else
            \State $X_{\text{next}} \leftarrow \text{RankedPool}(b, \mathcal{M}, \mathcal{C}_k, \kappa)$ \Comment{Fallback: best-ranked candidate of an in-branch pool ($\mathcal{M}$ alone for BOinG-inc)}
        \EndIf
    \Else
        \If{\textsc{region} $=$ partition}
            \State $\mathcal{B} \leftarrow \text{subspace\_extraction}(\mathbf{x}_g, \mathcal{M})$ \Comment{Extract local subspace $\mathcal{B}$}
        \Else
            \State $\mathcal{I} \leftarrow \text{BallSamples}(\mathbf{x}_g, R)$ \Comment{Sample inspectors within $\mathcal{B}(\mathbf{x}_g, R)$}
            \State $\mathcal{R} \leftarrow \text{rank}(\mathcal{I}; \mathcal{M}, \mathcal{C}_k, \kappa)$ \Comment{Feasible-first ranking with optimism $\kappa$}
            \State $\mathcal{I}_{\text{best}} \leftarrow \text{Top } P_\% \text{ of sorted } \mathcal{I}$ \Comment{Select the best inspectors}
            \State $\mathcal{B} \leftarrow \text{define\_TR}(\mathcal{I}_{\text{best}} \cup \{\mathbf{x}_g\})$ \Comment{Smallest hyperrectangle containing $\mathcal{I}_{\text{best}}$ and $\mathbf{x}_g$}
        \EndIf
        \State Fit local models $(\mathcal{G}, \mathcal{G}_k)$ on branch of $\mathbf{x}_g$
        \State $X_{\text{next}} \leftarrow \arg\max_{\mathbf{x} \in \mathcal{B}} \alpha(\mathbf{x}; \mathcal{G}, \mathcal{G}_k)$ \Comment{Local search in $\mathcal{B}$}
    \EndIf
    \State $Y \leftarrow f(X_{\text{next}})$ \Comment{Evaluate objective}
    \State $\Gamma \leftarrow c_k(X_{\text{next}})$ \Comment{Evaluate constraints}
    \State $\mathcal{S} \leftarrow \mathcal{S} \cup \{(X_{\text{next}}, Y, \Gamma)\}$ \Comment{Update samples}
    \State Fit surrogate models $(\mathcal{M}, \mathcal{C}_k)$ over $\Omega$; if \textsc{router} $=$ TS, update router posterior of $b$
    \State $\mathbf{x}_{\text{best}} \leftarrow \arg\min_{\mathbf{x} \in \mathcal{S}} \{f(\mathbf{x}) : c_k(\mathbf{x}) \le 0 \;\forall k\}$ \Comment{Update best feasible}
\EndWhile
\State \Return $\mathbf{x}_{\text{best}}$ \Comment{Return best}
\end{algorithmic}
\end{algorithm*}

\begin{figure}[t]
    \centering
    \includegraphics[width=\linewidth]{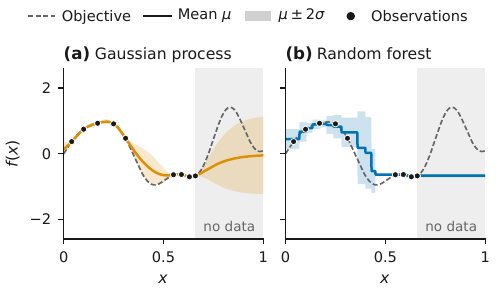}
    \caption{Comparison between GP (a) and RF (b) uncertainty modelling on a one-dimensional test function with nine observations. The GP uses a Mat\'ern $\nu=5/2$ kernel, the RF ten trees on bootstrap samples, with the mean and variance of Equations~\ref{eq:rf_mean} and \ref{eq:rf_var}. In the region without data, the GP variance grows, while all trees predict nearly the same value and the RF variance stays close to zero}
    \label{fig:gp_rf}
\end{figure}

The uncertainty estimates of a GP and of a random forest (\autoref{sec:rf}) are compared in \autoref{fig:gp_rf}.

\section{Crash-tube model}\label{app:crash_model}

The parameters consist of the width of the column, the width of the stiffeners, the thickness for both the outside perimeter and stiffeners, and the length of the column.
In addition, a dimple section is added as a trigger, which lowers the initial peak force and starts a progressive folding pattern instead of global bending \citep{kim_new_2002}.
For the dimple, two parameters are needed, the dimple depth and the axial position at which it is applied as a ratio of the length.
All in all, this results in seven continuous design parameters, listed in \autoref{tab:design_params}.
To add a category to the design problem, the material of the section is chosen between aluminium, steel, and titanium.

The column is pinned at the base plate, and the loading consists of an impactor at a speed of 12 m/s.
The impact is applied either directly on the tube or at an oblique angle.
The reason for adding an oblique angle is to introduce multiple failure modes.
With an oblique angle, the structure has an option to buckle if it is compliant enough, and otherwise it will show a folding pattern.
Without an angle, the failure mode in the energy range of the optimisation is a folding pattern on the finest mesh of the fidelity study, and global bending under direct impact appears only at 9.0 kJ, above that range; on some of the coarser meshes, one of its test designs shows a mixed mode or global bending (Online Resource~1, Section~S3).
The modelling has been done using a combination of GMSH and OpenRadioss, as these are completely open-source, with the full geometry scripted in Python.
To model the material, an isotropic elasto-plastic material is maintained based on the Johnson-Cook material model \citep{johnson_constitutive_1983}, with the constants of \autoref{tab:material_parameters}, in which the strain-rate dependency and the temperature effects are neglected.
The constants $A$, $B$ and $n$ are those of 4340 steel and 7039 aluminium in \citet{johnson_constitutive_1983} and of Ti-6Al-4V in \citet{lesuer_experimental_1999}.
A symmetry line is added at $y=w/2$ to split the model in half, and the mesh is an extruded profile of quad elements without local refinement.
In OpenRadioss, a QEPH element is enforced, a reduced integration element that suppresses hourglass modes through the physical stabilisation of \citet{zeng_new_1998}, with five integration points through the thickness.
The OpenRadioss type 25 interface is used as automatic contact formulation \citep{openradioss_intertype25_nodate}, with a Coulomb friction coefficient of 0.25.
With adaptive mass scaling (AMS), a selective mass scaling \citep{olovsson_selective_2005}, non-diagonal terms are added to the mass matrix that lower the eigenfrequencies of the elements without affecting the rigid-body translation, and OpenRadioss compensates the lumped mass so that the total mass stays constant \citep{radioss_ams_nodate}.

\begin{table}[t]
    \centering
    \caption{Design parameters of the crash tube and their sampling ranges}
    \label{tab:design_params}
    \footnotesize\setlength{\tabcolsep}{3pt}
    \begin{tabular}{@{}llccc@{}}
        \toprule
        Parameter & Symbol & Range & Unit & Scale \\
        \midrule
        Length            & $l$          & $[220.0,\ 350.0]$ & mm & Log \\
        Width             & $w$          & $[60.0,\ 120.0]$ & mm  & Log \\
        Stiffener width   & $c$          & $[10.0,\ 15.0]$ & mm   & Log \\
        Outer wall thickness & $t_o$     & $[0.6,\ 2.0]$ & mm     & Log \\
        Inner wall thickness & $t_i$     & $[0.6,\ 2.0]$ & mm     & Log \\
        Dimple depth      & $D_{\text{dimple}}$ & $[0.0,\ 5.0]$ & mm     & Linear \\
        Dimple axial position & $Z_{\text{rel}}$ & $[0.50,\ 0.75]$ & --   & Linear \\
        \bottomrule
    \end{tabular}
\end{table}

\begin{table}[t]
\centering
\caption{Johnson-Cook material parameters and mechanical properties of the three materials of the crash tube}
\label{tab:material_parameters}
\footnotesize
\setlength{\tabcolsep}{3pt}
\begin{tabular}{@{}lcccccc@{}}
\toprule
\textbf{Material} & $\rho$ & $E$ & $\nu$ & $A$ & $B$ & $n$ \\
 & [g/mm$^3$] & [MPa] & [--] & [MPa] & [MPa] & [--] \\
\midrule
Steel     & $7.8 \times 10^{-3}$ & 210,000 & 0.3 & 792 & 510 & 0.26 \\
Aluminium & $2.7 \times 10^{-3}$ &  70,000 & 0.3 & 337 & 343 & 0.41 \\
Titanium  & $4.4 \times 10^{-3}$ & 113,000 & 0.3 & 862 & 331 & 0.34 \\
\bottomrule
\end{tabular}
\footnotetext{$\rho$ density, $E$ Young's modulus, $\nu$ Poisson's ratio, $A$ yield stress, $B$ hardening constant, $n$ hardening exponent}
\end{table}

\subsection{Evaluation of a design and failed simulations}\label{sec:crash_evaluation}
\begin{figure*}[t]
    \centering
    \includegraphics[width=\textwidth]{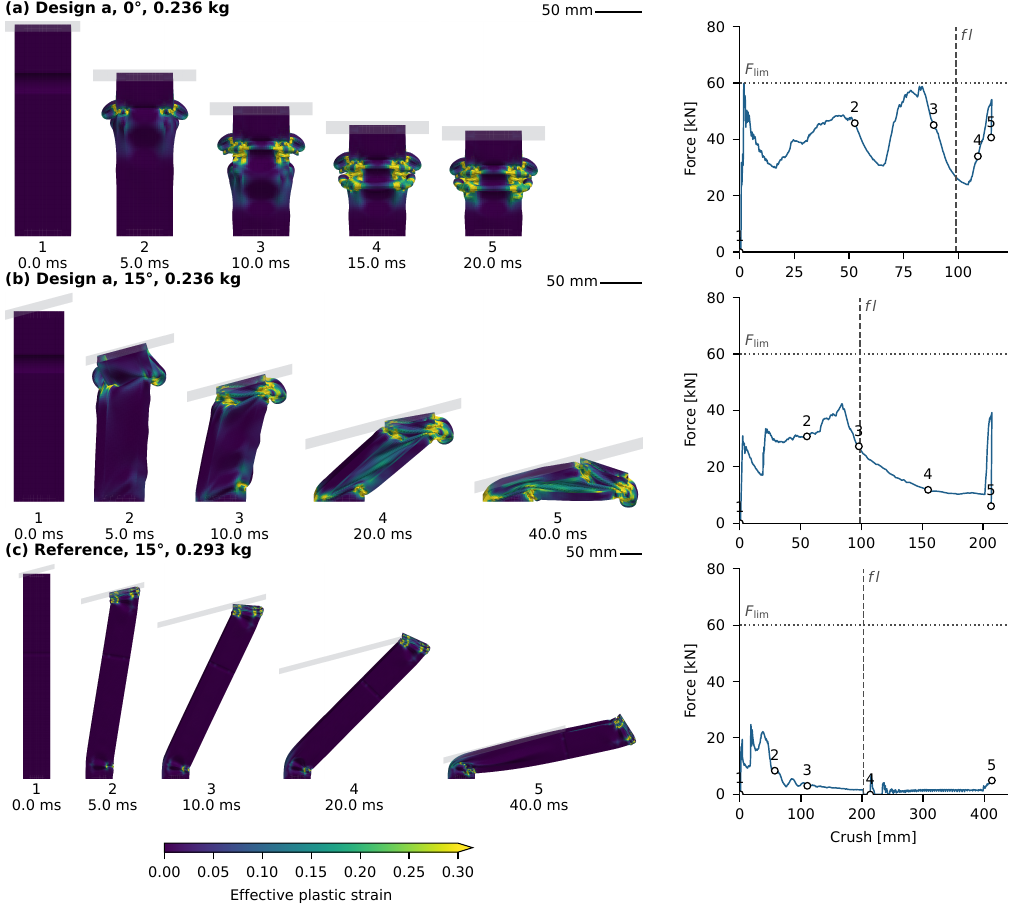}
    \caption{Failure modes of the crash tube at $E=4.66$ kJ, with five frames per row and the force-crush curve, each row at its own scale (scale bar 50 mm). (a) Progressive folding under axial impact of a test design of the fidelity study (aluminium, $l=220$ mm, $w=60$ mm, $c=10$ mm, $t_o=1.0$ mm, $t_i=2.0$ mm, dimple of 5.0 mm at $0.75\,l$, 0.236 kg); the tube stops the impactor at 19.0 ms after 115 mm, beyond $f\,l=99$ mm. (b) The same design under $15^\circ$ impact, which bends globally, with $F_{\mathrm{peak}}=42.4$ kN, $d_{\max}=207$ mm and $u_{\mathrm{lat}}=114$ mm, arrested at 38.2 ms. (c) The reference tube (aluminium, $l=450$ mm, 0.293 kg) under $15^\circ$ impact, which bends globally and slides off the impactor, so that the impactor is not stopped, with a crush of 413 mm and $u_{\mathrm{lat}}=367$ mm at 40 ms. The solver stops at 44.3 ms on an error of the contact, which makes this a failed and therefore infeasible simulation; frames and curve run up to 39.97 ms. The frames are at 0, 5, 10, 15 and 20.0 ms in (a) and at 0, 5, 10, 20 and 40.0 ms in (b, c)}
    \label{fig:crash_failure_modes}
\end{figure*}

The margins are shown in \autoref{fig:crash_setup}c,d; $g_2$ excludes designs that collapse by global bending instead of progressive folding (\autoref{fig:crash_failure_modes}), and $F_{\lim}$ represents the maximum load that may be transferred to the surrounding structure.
The absolute displacement used for $g_1$ counts the rebound of a stiff tube past its starting point as crushing, and $u_{\text{lat}}$ is taken up to 0.5 ms after $d_{\text{max}}$ is reached.

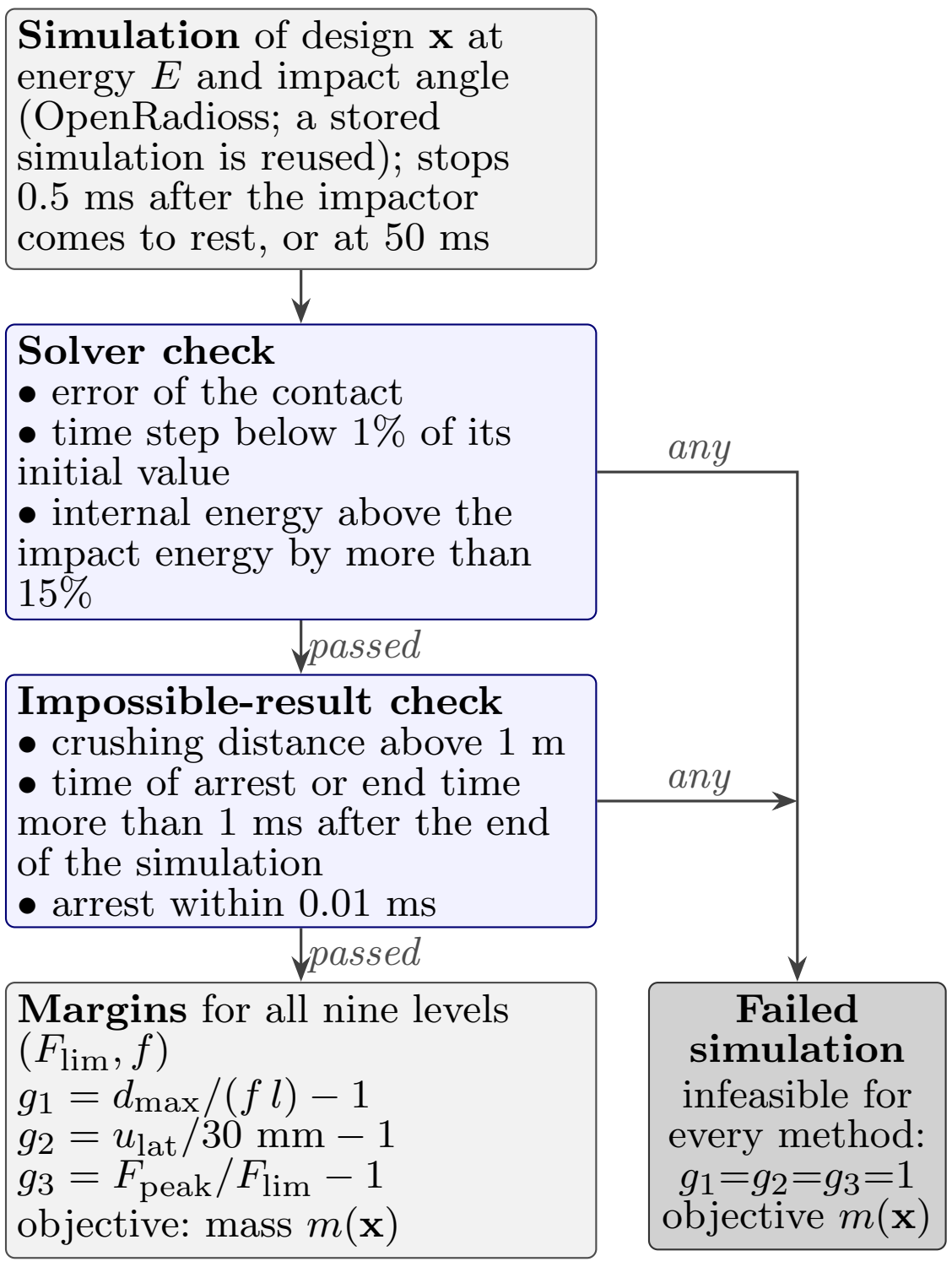
\begin{figure}[t]
    \centering
    \begingroup
\hyphenpenalty=10000\exhyphenpenalty=10000%
\begin{tikzpicture}[
    font=\scriptsize,
    >={Stealth[length=2mm]},
    stage/.style={draw=black!70, rounded corners=2pt, fill=black!5, align=flush left,
                  text width=4.45cm, inner sep=2.5pt},
    check/.style={stage, draw=blue!45!black, fill=blue!5},
    fail/.style={stage, draw=black!80, fill=black!18, text width=2.15cm, align=center},
    flow/.style={->, draw=black!75, line width=0.6pt},
    lab/.style={font=\scriptsize\itshape, text=black!70, inner sep=1pt},
    node distance=0.42cm,
]
\node[stage] (call) {\textbf{Simulation} of design $\mathbf{x}$ at energy $E$ and impact angle
    (OpenRadioss; a stored simulation is reused); stops 0.5~ms after the impactor comes to rest, or at 50~ms};
\node[check, below=of call] (solver) {\textbf{Solver check}\\
    $\bullet$ error of the contact\\
    $\bullet$ time step below 1\% of its initial value\\
    $\bullet$ internal energy above the impact energy by more than 15\%};
\node[check, below=of solver] (imp) {\textbf{Impossible-result check}\\
    $\bullet$ crushing distance above 1 m\\
    $\bullet$ time of arrest or end time more than 1 ms after the end of the simulation\\
    $\bullet$ arrest within 0.01 ms};
\node[stage, below=of imp] (marg) {\textbf{Margins} for all nine levels $(F_{\lim}, f)$\\[1pt]
    $g_1 = d_{\text{max}}/(f\,l) - 1$\\
    $g_2 = u_{\text{lat}}/30\ \text{mm} - 1$\\
    $g_3 = F_{\text{peak}}/F_{\lim} - 1$\\
    objective: mass $m(\mathbf{x})$};
\node[fail, anchor=north west] (failed) at ($(marg.north east)+(0.4,0)$) {\textbf{Failed simulation}\\[1pt]
    infeasible for every method:\\ \mbox{$g_1{=}g_2{=}g_3{=}1$}\\ objective $m(\mathbf{x})$};
\draw[flow] (call) -- (solver);
\draw[flow] (solver) -- node[lab, right] {passed} (imp);
\draw[flow] (imp) -- node[lab, right] {passed} (marg);
\draw[flow] (solver.east) -| node[lab, pos=0.25, above] {any} (failed.north);
\draw[flow] (imp.east) -- node[lab, above] {any} (imp.east -| failed.north);
\end{tikzpicture}
\endgroup
    \caption{Evaluation of a design in the crash study over impact energies. A simulation that fails the solver check or the impossible-result check is a failed simulation, which enters every method as an infeasible evaluation, with all three margins at 1 and the mass as objective. Otherwise one simulation gives the margins of all nine constraint levels. On the conditional crash tube (Online Resource~1, Section~S6.5) the tree-based variants omit failed simulations instead}
    \label{fig:flow_evaluation}
\end{figure}

Every simulation is stored, so that the Sobol initial design of a seed, the same for all methods, is simulated only once, and the mass is treated as a black-box objective.
When failed simulations were left out of the fit, as for the tree-based variants on the conditional crash tube below, 41 to 85 of the 100 evaluations of the first GP runs failed, and in five of nine runs the GP proposed one failing design 41 to 73 times, as a failure left out of the fit does not change the next proposal, the known weakness of rejecting failed evaluations \citep{bussemaker_surrogate-based_2024}.
In the crash study a failed simulation is therefore an infeasible evaluation for every method (\autoref{fig:flow_evaluation}).
This replaces a failed evaluation by fixed infeasible values, similar to the imputation of \citet{forrester_recent_2009}; predicting the probability of viability with a classifier or a GP, which is among the strategies that \citet{bussemaker_surrogate-based_2024} found to perform best, is not used here.
Of all stored simulations, seven from two nodes of the cluster give an impossible result, five of them in runs at the strict and the permissive level, and on another node four of these five designs are infeasible at the level of their run and the fifth stops on an error of the contact.
One of them, the 99th evaluation of seed 9 of BOinG-inc at the permissive level, 6.45 kJ and axial impact, had been recorded as feasible and lighter than any other feasible design of the problem, and it would have become the best known mass, the reference of the relative masses and tests of all six methods.
An optimiser seeks out such a corrupted simulation, as a light tube reported as feasible looks like the best design, so that even a rare corruption can bias a comparison towards an infeasible optimum; the check removes this design, and the run is not repeated, as the evaluation could change only its last proposal.
One further evaluation, in seed 9 of BOinG-inc at $E=6.45$ kJ, axial impact, $F_{\lim}=40$ kN and $f=0.45$, was counted as failed because its output ended mid-line at 7.7 ms; simulated again, it is infeasible ($g_1=0.74$, $g_3=1.02$), and as no design is feasible for this problem, it changes no reported best mass or rank.

The discretisation follows from a fidelity study on 24 test designs (Online Resource~1, Section~S3), and the study uses a mesh of 2.0 mm with conventional nodal mass scaling to a time step of $2\cdot10^{-4}$ ms, with a median run time of 0.76 hours on one processor.
It meets the acceptance criteria of Online Resource~1, Section~S3 except for the failure mode under oblique impact, which is that of the finest mesh in 87\% and 89\% of the cases at $10^\circ$ and $15^\circ$; a mesh of 1.8 mm meets all criteria at 3.4 times the run time, and the deviation is accepted for the cost.

\clearpage

\end{appendices}

\label{refs:start}%
\bibliography{refs}

\end{document}